\documentclass[lettersize,journal]{IEEEtran}
\usepackage{amsmath,amssymb,amsfonts, amsthm}
\usepackage{algorithmic}
\usepackage{algorithm}
\usepackage{array}
\usepackage[caption=false,font=normalsize,labelfont=sf,textfont=sf]{subfig}
\usepackage{textcomp}
\usepackage{stfloats}
\usepackage{url}
\usepackage{verbatim}
\usepackage{graphicx}
\usepackage{cite}
\usepackage{tikz}

\usetikzlibrary{positioning, arrows.meta, fit, backgrounds, shapes.geometric, calc}

\usepackage{balance}

\usepackage{textcomp}
\usepackage{xcolor}
\def\BibTeX{{\rm B\kern-.05em{\sc i\kern-.025em b}\kern-.08em
    T\kern-.1667em\lower.7ex\hbox{E}\kern-.125emX}}

\newtheorem{assumption}{Assumption}

\newtheorem{theorem}{Theorem}
\newtheorem{lemma}{Lemma}

\newtheorem{corollary}{Corollary}

\newcommand\norm[1]{\left\lVert#1\right\rVert}

\DeclareMathOperator*{\argmin}{arg\,min}

\def\ee{{\epsilon}}

\def\be{\begin{equation}}
\def\bea{\begin{eqnarray}}
\def\beas{\begin{eqnarray*}}
\def\eea{\end{eqnarray}}
\def\eeas{\end{eqnarray*}}

\def\bi{\begin{itemize}}
\def\ee{\end{equation}}
\def\ei{\end{itemize}}

\def\mR{ \mathbb{R}}

\def\mC{ \mathbb{C}}
\def\mI{ \mathbb{I}}
\newcommand{\E}{\mathbb{E}}

\newcommand{\mcR}{{\mathcal{R}}}
\newcommand{\mcH}{{\mathcal{H}}}
\newcommand{\mcHp}{{\mathcal{H}^\perp}}

\newcommand{\mba}{{\mathbf{a}}}
\newcommand{\mbb}{{\mathbf{b}}}

\newcommand{\mbD}{{\mathbf{D}}}

\newcommand{\mbe}{{\mathbf{e}}}

\newcommand{\mbg}{{\mathbf{g}}}
\newcommand{\mbG}{{\mathbf{G}}}
\newcommand{\mbtG}{{\tilde{\mathbf{G}}}}

\newcommand{\mbh}{{\mathbf{h}}}
\newcommand{\mbH}{{\mathbf{H}}}
\newcommand{\mbA}{{\mathbf{A}}}

\newcommand{\mbDD}{{\mathbf{\Delta}}}

\newcommand{\mbM}{{\mathbf{M}}}

\newcommand{\mbP}{{\mathbf{P}}}

\newcommand{\mbR}{{\mathbf{R}}}

\newcommand{\mbr}{{\mathbf{r}}}
\newcommand{\mbs}{{\mathbf{s}}}
\newcommand{\mbu}{{\mathbf{u}}}
\newcommand{\mbv}{{\mathbf{v}}}
\newcommand{\mbT}{{\mathbf{T}}}
\newcommand{\mbU}{{\mathbf{U}}}

\newcommand{\mbS}{{\mathbf{S}}}

\newcommand{\mbw}{{\mathbf{w}}}

\newcommand{\mbx}{{\mathbf{x}}}
\newcommand{\mby}{{\mathbf{y}}}
\newcommand{\mbn}{{\mathbf{n}}}
\newcommand{\mbY}{{\mathbf{Y}}}
\newcommand{\mbz}{{\mathbf{z}}}
\newcommand{\mbZ}{{\mathbf{Z}}}

\newcommand{\mblambda}{{\mathbf{\lambda}}}
\newcommand{\mbee}{{\mathbf{\eta}}}
\newcommand{\mrho}{{\mathbf{\rho}}}

\newcommand{\tr}[1]{\operatorname{tr}\left( #1 \right)}

\makeatother

\usepackage{babel}

\begin{document}

\title{Steering a Hive: Scale-Free Beamforming \\ for Very Large Antenna Arrays}

\author{\IEEEauthorblockN{ Raghu Mudumbai \textit{Member},}
	\and
	\IEEEauthorblockN{ Bradley Hamilton \textit{Student Member},}
\and
\IEEEauthorblockN{ Soura Dasgupta \textit{Life Fellow IEEE}}
\thanks{.Supported in part by   NSF Grant  2540120. The authors are with the Department of Electrical \& Computer Engineering Electrical \& Computer Engineering, University of Iowa, Iowa City, IA 52242. email:\{rmudumbai, dasgupta\}@engineering.uiowa.edu, bradley-hamilton-1@uiowa.edu.} 
}



\maketitle

\begin{abstract}
We consider the general problem of a very large antenna array that seeks to detect a desired signal by optimally combining the signals received by each array element at an array processor without prior channel knowledge. While large arrays can deliver proportionally large beamforming gains, the array size is limited in practice by computational and bandwidth requirements that grow with the number of elements with classical array processing techniques. We propose a novel method to overcome this bottleneck that imposes a constraint that the array must always function as a {\em hive collective}. Specifically, we require that the array processor can only access aggregate information from the array as a whole and has no access to the raw received signals or other local information at individual array nodes. Likewise, all information from the array processor must be addressed to the array as a whole and be independent of the array size. Thus individual array nodes are rendered entirely invisible to each other and to the array processor. This ensures that all processing in the array is completely {\em scale-free}. We demonstrate this concept with an iterative optimization algorithm that allows the array elements to adaptively learn the optimal zero-forcing beamforming weights in a distributed fashion guided by a small amount of feedback from the array processor without requiring any prior channel knowledge.
\end{abstract}


\section{Introduction and Motivation} \label{sec:intro}

We consider a very large antenna array with $N \gg 1$ receiving elements that seek to extract signals transmitted from $M$ transmitters in  the presence of noise, and without prior Channel State Information (CSI) with each transmitter effectively interfering with the others. This is the classic problem of receive beamforming and it is well-known that the signal to interference and noise ratio (SINR) can be scaled up proportional to the size $N$ of the array by optimally combining the raw received signals from each of the $N$  array elements. Similarly, other performance metrics such as energy efficiency and channel capacity also increase with array size. Thus, as a general rule, it is desirable to scale array size $N$ to be as large as possible for most applications. Indeed, massive multi-input, multi-output (MIMO) arrays have become a key enabling technology for modern cellular networks \cite{prasad2017energy}.

In practice the array size is limited less by {\it hard} factors such as size, cost and power consumption \cite{puglielli2015massive}, and more by {\it soft} factors such as fronthaul bandwidth requirements \cite{liu2015fronthaul} and the computational costs of acquiring channel state information (CSI) \cite{zhuang2025decentralized}.

In this work, we propose a new method for learning the optimal beamforming weights adaptively under which the computational and information exchange bandwidth overheads at the array are completely independent of array size $N$ (though they may grow with the number of transmitters $M$). We achieve this by organizing the array as  a {\em hive collective}, a concept introduced in our preliminary work \cite{icassp26}, that will be developed in the sequel. The basic idea is to require minimal capabilities at the array elements beyond amplifying and forwarding their received signals, and requiring the computational complexity at the array processor to be {\it scale-free} in the sense that it is independent of array size $N$ (though it may depend on $M$). Thus, individual array elements can be kept simple and inexpensive and the array can scale indefinitely. We further explore the relationship between our proposed collective array architecture and 5G cellular standards in Section \ref{sec:cellular}.

\subsection{Related Work.}

Fronthaul bandwith and channel estimation costs have been widely recognized as key bottlenecks in scaling up large MIMO arrays. There is thus great interest in distributed signal processing methods \cite{xu2025distributed} for overcoming these bottlenecks. More broadly the idea of distributed MIMO (DMIMO) allows for even larger arrays if the synchronization and coordination challenges can be addressed \cite{goguri2016class,kumar2016distributed,peiffer2017experimental, kozick2024distributed}. Many variations of the distributed MIMO concept have been proposed and studied for cellular networks \cite{ngo2024ultradense, forenza2015achieving}. Our  {\em collective array} concept is entirely different from such previous ideas for distributed processing  as hierarchical subarrays \cite{heath2016subarray, madhow2019subarray}.

\subsection{Contributions and Outline.}

Our main contribution is to show the feasibility of the {\it scale-free} collective array. Specifically we describe a distributed algorithm that allows each element of a {\it collective array} to adaptively learn its own row of the Zero Forcing Beamforming  (ZFBF) matrix $\mbZ$. The array can synthesize on-demand an SNR maximizing estimate of the signal $s_m(t)$ from any transmitter $m$ by applying the weights $\mbz_m \equiv \mbZ(:,m)$ from the estimated ZFBF matrix to the received signals $\mbr(t)$. We note that aggregate feedback is also used in \cite{kumar2016distributed} where transmitters use common feedback from receivers to form a beam at one  and nulls at all others. That work however, assumes that each transmitter knows its local chnnel state information (CSI) to each receiver an assumption this paper discards.

We start by defining terms and a formal problem statement in Section \ref{sec:probstat}. Section \ref{sec:icalg} presents an iterative algorithm for computing the zero-forcing beamforming weights and its implementation in a collective array. Section \ref{sec:props} presents a theoretical analysis of the convergence of the beamforming algorithm and Section \ref{ssim} presents simulations that show improved SINR with larger $N$ with the proposed algorithm.

\section{Problem Statement} \label{sec:probstat} 

Suppose $\mbs(t) = [s_1(t)~s_2(t)~ \cdots s_M(t)]^T$ is the vector of (the complex envelopes of the transmitted radio-frequency) signals from $M$ transmitters and $\mbr(t) \doteq [r_1(t)~r_2(t)~\dots~r_N(t)]^T$ the vector of received signals at the elements of a receiving array. The signal received by an individual antenna element consists of a  mixture of signals from the various transmitters. We can write the received signal at the $n$-th array element as $r_n(t) = \sum_{m=1}^M h_{n,m} s_m(t) + \eta_n(t)$ where $h_{m,k}$ is the channel response from transmitter $m$ to array element $n$ and $\eta_n(t)$ the receiver noise. In vector form we have:
\begin{align}
\mbr(t) &= \mbH \mbs(t) + \mbee(t) \label{eq:rx}
\end{align}
where $\mbs(t) = [s_1(t),\cdots,s_M(t)]^T$ is the vector of (the complex envelopes of the transmitted radio-frequency) signals from $M$ transmitters, $\mbr(t) \doteq [r_1(t)~r_2(t)~\dots~r_N(t)]^T$ the vector of received signals and $\mbee(t) \doteq [\eta_1(t)~\eta_2(t)~\cdots~\eta_N(t)]^T$ the receiver noise vector. The channel matrix $\mbH$ is defined as:
\begin{align}
    \mbH &= [\mbh_1~\mbh_2~\dots~\mbh_M]
    	&\equiv  \begin{bmatrix}
    h_{1,1}~h_{1,2}~\dots~h_{1,M} \\
    h_{2,1}~h_{2,2}~\dots~h_{2,M}  \\
    \vdots \\
    h_{N,1}~h_{N,2}~\dots~h_{N,M}  \\
\end{bmatrix}.
\end{align}
where the $1 \times N$ vectors $\mbh_m\doteq [h_{1,m}~h_{2,m}~\dots~h_{N,m}]^T,~m=1,2,\dots M$ are the vector channel responses from each of the $M$ transmitters to the array elements.

The number of sources cannot be larger than the array size i.e. $M \leq N$, but is otherwise arbitrary. We consider the setting where the array size $N$ is scaled while keeping $M$ fixed. Our goal is find the zero-forcing beamforming (ZFBF) matrix:
\begin{align}
 \mbZ \doteq \mbH \left( \mbH^H \mbH \right)^{-1}
\label{eq:zf}
\end{align}
It is known \cite{tse2005wireless} that weights $\mbz_1 \equiv \mbZ{}(:,1)$ (i.e. the first column of the ZFBF matrix) applied to the received signals $\mbr(t)$ yields $\mbz_1^H \mbr(t) \equiv s_1(t) +\mbz^H \mbee(t)$ which achieves the best possible SNR for the signal $s_1(t)$ from the first transmitter while zeroing out the signals $s_2(t),\cdots,s_M(t)$ from the other transmitters: $\mbz_1^H \mbr(t) \equiv \sum_{n=1}^N \mbZ^*(n,1) r_n(t) \equiv s_1(t) + n_1(t)$ where the noise term is $n_1(t) \equiv \mbz_1^H \mbee(t)$. The $n$-th element of the weight vector $\mbz$ is the complex-valued gain applied to the received signal $r_n(t)$ at element $n$ in constructing the combined signal $y(t)=\mbz^H \mbr(t)$.

The ZFBF matrix $\mbZ$ can be computed from its definition in (\ref{eq:zf}) if estimates of the channel matrix $\mbH$ are available. Channel estimation is a key array processing task and a potential bottleneck on array scaling because the channel matrix $\mbH$ grows with the array size. Assuming that the signals $s_m(t)$ from each transmitter contain known pilot signals, the channel gains $h_{n,m}$ from all transmitters $m=1,2, \dots, M$ to array element $n$ can be estimated from the received signal $r_n(t)$ at element $n$. However, performing this estimation locally requires significant computational complexity at each array element. Further, the ZFBF weights cannot be obtained directly from local channel estimates; instead the channel estimates must still be sent to a array processor to compute $\mbZ$ from (\ref{eq:zf}). This computation can also be fully centralized by forwarding all of the individual received signals $r_n(t)$ to the array processor. In both cases, the computational and bandwidth requirements on the array elements and/or the array processor \textit{grows with $N$.} We propose a different approach for scalability by restricting the type of computations that can be performed in the array through what we call \textit{aggregate information}.

\subsection{An Array as a Hive Collective} \label{sec:cadef}

A {\it collective array} (CA) consists of three components: (a) $N$ {\it array elements}, (b) an {\it array processor}, and (c) a {\it pre-fronthaul network} that connects the array elements to the array processor.  Each of the three components are {\it smart} i.e. have computational capabilities, but the type of computations and information exchanges allowed in the array are strongly restricted to ensure scalability.
\begin{itemize}
\item {\bf Array element} $n$ forwards an amplified copy $w^*_n r_n(t)$ of its own received signal $r_n(t)$ to the pre-fronthaul network where the complex-valued weight $w_n$ can be adaptively adjusted by element $n$ using local information and feedback messages periodically sent by the array processor. These feedback messages are \textit{common} to all array nodes and their information content is independent of array size.
\item {\bf The pre-fronthaul network} computes sums of local signals, numbers, vectors or matrices from the array elements using a relay method to generate {\it aggregate signals, numbers, vectors or matrices} and forwards them to the array processor. 
\item {\bf The array processor} receives an aggregate signal and some additional aggregate information from the pre-fronthaul network, performs computations and sends common feedback messages to all array elements. Crucially, the array processor only has access to aggregate quantities; in particular, the array processor cannot access the raw received signal $r_n(t)$ -- or any other local information -- at individual array nodes.
\end{itemize}

\begin{figure*}[htb]
\begin{center}


\begin{tikzpicture}[
    font=\sffamily\small,
    >=Stealth,
    block/.style={
        draw, 
        rectangle, 
        minimum width=2cm, 
        minimum height=1cm, 
        align=center, 
        fill=gray!10, 
        line width=0.8pt
    },
    sum/.style={
        draw, 
        circle, 
        minimum size=0.6cm, 
        fill=gray!5, 
        line width=0.8pt,
        inner sep=0pt
    },
    container/.style={
        draw, 
        dashed, 
        inner sep=0.4cm, 
        fill=gray!2, 
        fill opacity=0.5, 
        line width=0.8pt
    },
    mastercontainer/.style={
        draw,
        solid,
        inner sep=0.6cm,
        fill=gray!5,
        line width=1pt
    },
    antenna/.style={
        shape=regular polygon, 
        regular polygon sides=3, 
        minimum size=0.4cm,
        draw,
        fill=gray!30,
        line width=0.8pt,
        shape border rotate=180,
        append after command={
            \pgfextra{
                \draw[line width=0.8pt] (\tikzlastnode.south) -- ++(0,-0.4);
            }
        }
    }
]

    \coordinate (src_ref) at (-4.5, 0);
    
    \node[antenna, label={[font=\sffamily, xshift=1cm,yshift=-0.7cm]right:$s_1(t)$}] (s1) at ($(src_ref) + (0.2, 0)$) {};
    
    \node[antenna, label={[font=\sffamily, xshift=1cm,yshift=-0.7cm]right:$s_2(t)$}] (s2) at ($(s1) + (-0.5, -2)$) {};
    
    \node at ($(s2) + (0.5, -1.5)$) {$\vdots$};
    
    \node[antenna, label={[font=\sffamily, xshift=1cm,yshift=-0.7cm]right:$s_M(t)$}] (sm) at ($(s2) + (1, -3.5)$) {};

    \node[block, right=4.5cm of s1, yshift=-0.2cm] (r1) {$r_1(t)$};
    
    \node[block, below=0.6cm of r1] (r2) {$r_2(t)$};
    
    \node[block, below=0.6cm of r2] (r3) {$r_3(t)$};

    \node[below=0.4cm of r3] (dots1) {$\vdots$};
    
    \node[block, below=0.4cm of dots1] (rn) {$r_N(t)$};

    \begin{scope}[shift={($(s1.center) + (1.0,0)$)}]
        \foreach \r in {0.4, 0.7, 1.0} {
            \draw[line width=1pt, gray!70] (-30:\r) arc (-30:30:\r);
        }
    \end{scope}

    \begin{scope}[shift={($(s2.center) + (1.0,0)$)}]
        \foreach \r in {0.4, 0.7, 1.0} {
            \draw[line width=1pt, gray!70] (-30:\r) arc (-30:30:\r);
        }
    \end{scope}

    \begin{scope}[shift={($(sm.center) + (1.0,0)$)}]
        \foreach \r in {0.4, 0.7, 1.0} {
            \draw[line width=1pt, gray!70] (-30:\r) arc (-30:30:\r);
        }
    \end{scope}

    \node[sum, right=1.5cm of r2] (sum2) {\textbf{+}};
    
    \node[sum, right=1.5cm of r3] (sum3) {\textbf{+}};
    
    \node[below=0.5cm of sum3] (dots2) {$\vdots$};
    
    \node[sum, right=1.5cm of rn] (sumn) {\textbf{+}};

    \node[block, right=3cm of sum3, minimum width=2.5cm, minimum height=1.5cm] (cp) {Array\\Processor};

    \draw[->, line width=0.8pt] (r1.east) -- ++(1.8,0) node[pos=0.25, xshift=0.3cm, above, font=\sffamily\footnotesize] {$w_1^*$} -- (sum2.north);
    \draw[->, line width=0.8pt] (r2.east) -- node[above, font=\sffamily\footnotesize] {$w_2^*$} (sum2.west);
    
    \draw[->, line width=0.8pt] (r3.east) -- node[above, font=\sffamily\footnotesize] {$w_3^*$} (sum3.west);
    \draw[->, line width=0.8pt] (sum2.south) -- (sum3.north);
    
    \draw[->, line width=0.8pt] (sum3.south) -- (dots2.north);
    \draw[->, line width=0.8pt] (dots2.south) -- (sumn.north);
    \draw[->, line width=0.8pt] (rn.east) -- node[above, font=\sffamily\footnotesize] {$w_N^*$} (sumn.west);

    \draw[->, line width=1.2pt] (sumn.east) -| 
        node[pos=0.25, above, font=\sffamily\bfseries\footnotesize] {Aggregate Signal} 
        node[pos=0.25, below, font=\sffamily\footnotesize] {$y(t)=\sum_{n=1}^N w_n^* r_n(t)$} 
        (cp.south);
    
    \begin{scope}[shift={(cp.west)}]
        \foreach \r in {0.6, 0.8, 1.0} {
            \draw[line width=1.2pt, black!60, dashed] (180-\r*30:\r) arc (180-\r*30:180+\r*30:\r);
        }
        \node[font=\sffamily\bfseries\scriptsize, text=gray!80, left=0.5cm of cp.west, yshift=0.7cm, align=center] {Aggregate \\ Feedback};
    \end{scope}

    \node[container, fit=(r1) (rn)] (array_box) [label={[font=\sffamily]above:Array Elements}] {};

    \node[container, fit=(sum2) (sumn)] (fronthaul_box) [label={[font=\sffamily]above:Pre-Fronthaul}] {};

    \begin{scope}[on background layer]
        \node[mastercontainer, fit=(array_box) (fronthaul_box) (cp), label={[font=\sffamily\bfseries\large]above:Collective Array}] (master_box) {};
    \end{scope}

\end{tikzpicture}

  \caption{Concept of a Collective Array.}
  \label{fig:hca}
  \end{center}
\end{figure*}
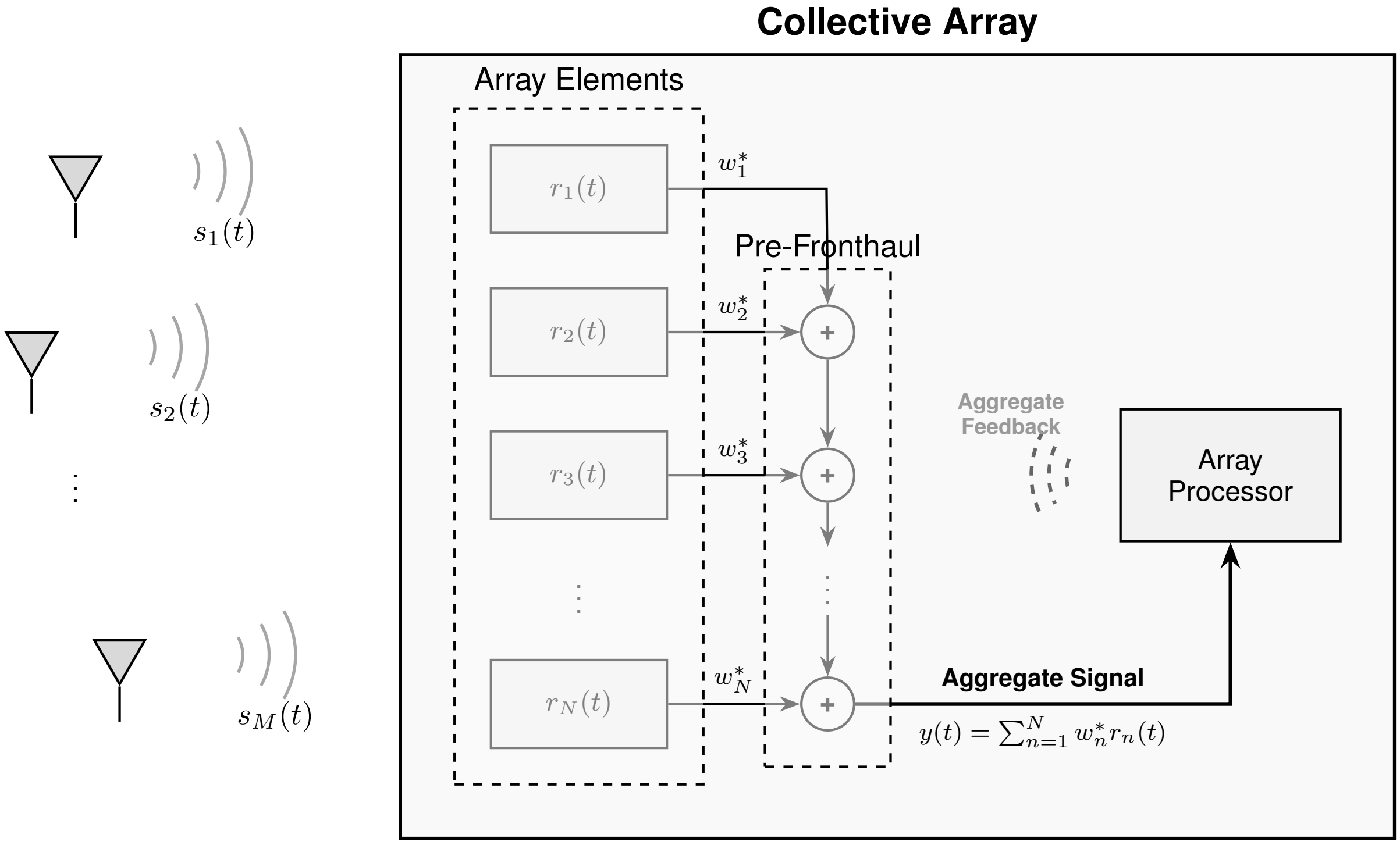


\noindent
{\bf Explanation.} The idea behind the {\it Collective Array} is that there is no communication to or from individual array elements. All communication from the array processor is addressed collectively to the array as a whole. Likewise in the other direction, the array processor only sees a single combined signal from the array as a whole. Array elements do not locally perform channel estimation or any other signal processing. They simply amplify and forward their local received signal which is synthesized into a single combined signal for the array processor. By design, this requires minimal capabilities at the array elements which are rendered entirely invisible to the array processor - and to each other. This avoids {\it multiplexing} information from individual array nodes and allows the receiver array to scale essentially indefinitely without increasing the computational complexity anywhere. 

The concept of a CA is illustrated in Fig. \ref{fig:hca}. Note that the computational complexity of the pre-fronthaul network does increase with array size, but the assumed capability --- the ability to synthesize aggregate signals --- is required to implement beamforming and is thus essential to the functioning of the array. While Fig. \ref{fig:hca} shows the pre-fronthaul network as a bank of adder circuits operating sequentially, this is presented as an illustrative example only; other architectures that may parallelize the summing operations or organize them hierarchically are possible and a detailed analysis of their advantages and trade offs is for future work.

\subsection{What a Hive Can (and Cannot) Compute} \label{sec:aggex}

We now provide examples of {\em aggregate} quantities that can be efficiently computed by a hive collective (and conversely quantities that {\em cannot} be so computed).

\begin{itemize}

\item {\bf Inner-products and norms.} Consider complex-valued vectors $\mba = [a_1,~a_2,~\dots,~a_N]^T,~\mbb=[b_1,~b_2,~\dots,~b_N]^T$ where $a_n,~b_n$ are only available at array element $n$. The inner-product can then be calculated as: $\langle \mba,\mbb \rangle = \mba^H \mbb \equiv \sum_{n=1}^N a^*_n b_n$ and similarly the norms $\norm{\mba},~\norm{\mbb}$.

\item {\bf Covariances.} Given a $N \times M$ matrix $\mbG$, whose $n$-th row $\mbg_n \equiv \mbG(n,.)$ is only available at array element $n$, the $M \times M$ covariance matrix defined as $C_\mbG=\mbG^H \mbG$ can be computed as $C_\mbG \equiv \sum_{n=1}^N \mbg^H_n \mbg_n$. More generally, given two $N \times M$ matrices $\mbG_1,~\mbG_2$ whose $n$-th rows are available at array element $n$, the matrix inner product $\mbG^H_1 \mbG_2$ can be computed. Note, however, that the matrix {\em outer-product} $\mbG \mbG^H$ is not an aggregate quantity by our definition and cannot be computed by the collective array.

\item {\bf Aggregate received waveform.} Consider the vector $\mbw=[w_1,~w_2,~\dots,~w_N]^T$ and the waveform $y(t)=\mbw^H \mbr(t) \equiv \sum_{n=1}^N w^*_n r_n(t)$, where the complex number $w_n$ and received waveform $r_n(t)$ are only available at array element $n$. Clearly $y(t)$ is an aggregate signal that can be synthesized by the pre-fronthaul network and forwarded to the central processor. 

\item {\bf Channel Projections.} This is probably the most important type of aggregate computation for our beamforming algorithm. Ignoring noise, with $\mbr(t)=\mbH \mbs(t)$, we can write the aggregate received waveform at the central processor as:
\begin{align}
y(t) &= \mbw^H \mbH \mbs(t) = \mby^H \mbs(t) \equiv \sum_{m=1}^M y^*_m s_m(t)
\end{align}
where $\mby=[y_1,~y_2,~\dots,~y_M]^T,~y_m=(\mbw^H \mbh_m)^*$ or equivalently $\mby^H = \mbw^H \mbH$. Note that $y_m$ represents the projection of the vector $\mbw$ with the channel vector $\mbh_m$ of transmitter $m$ to the array. The central processor can compute these projections by taking $M' \ge M$ samples of $y(t)$ at time instants $t_1,~t_2,\dots,~t_{M'}$:
\begin{align*}
\underbrace{    \begin{bmatrix}
    y(t_1) \\
    y(t_2) \\
    \vdots \\
    y(t_{M'}) \\
    \end{bmatrix} }_{\mathbf{t}}
    	&\equiv  \underbrace{ \begin{bmatrix}
    s^*_1(t_1)~s^*_2(t_1)~\dots~s^*_M(t_1) \\
    s^*_1(t_2)~s^*_2(t_2)~\dots~s^*_M(t_2) \\
    \vdots \\
    s^*_1(t_{M'})~s^*_2(t_{M'})~\dots~s^*_M(t_{M'}) \\
\end{bmatrix}}_{\mathbf{S}^H} \underbrace{\begin{bmatrix}
y_1 \\
y_2 \\
\vdots \\
y_M \\
\end{bmatrix}}_{\mby}.
\end{align*}
\end{itemize}
Specifically, with known matrix $\mathbf{S}$ i.e. known time samples of the transmitted signals $s_m(t_{m'})$, we can calculate the vector of projections $\mby \equiv \mbH^H \mbw = \left( \mathbf{S} \mathbf{S}^H \right)^{-1} \mathbf{S} \mathbf{t}$.

\subsection{Relationship with Cellular Base Station Architectures} \label{sec:cellular}

While our concept of collective array applies to MIMO wireless communication systems of all kinds and is in no way limited to specific mobile cellular networks, considering their economic, technological and cultural importance, we now discuss how our proposed concepts relate to 5G and future cellular standards. Historically, as cellular standards have grown in complexity, the physical layer functionality of a Base Station have evolved towards a modular implementation \cite{4Gmodular}. Thus the 4G standard split the Base Station functions \cite{lanzani2009remote} between a Remote Radio Head (RRH) and Baseband Unit (BBU) with a standardized networking interface (CPRI) \cite{cpri2016overview} between them to promote interoperability. The 5G standard further refined these functions \cite{perrin2017evolving}: the RF processing was now located in a Radio Unit (RU) that may include an Active Antenna Unit (AAU) controlling a multi-element antenna array \cite{5Gantenna}, and the baseband functions were further disaggregated \cite{RAN5G} into a Distributed Unit (DU) for latency-sensitive signal processing tasks, and a Centralized Unit (CU) for higher level functions that can be controlled from a cloud server. These modular components are interconnected through a Radio Access Network (RAN) \cite{polese2023oran} which itself consists of multiple components including a {\it fronthaul} network  \cite{rommel2018fronthaul} transporting baseband I-Q samples between the RU and DU, and {\it midhaul} and {\it backhaul} networks interconnecting CUs to DUs and further out to the core network respectively \cite{5Gbackhaul}. This trend towards modularity and virtualization can be expected to continue with the expected increased complexity of 6G and future cellular networks \cite{5g6g}.

Our abstract model of a Collective Array described in Section \ref{sec:cadef} represents a further disaggregation of the 5G model of a Base Station: while in the 5G model array processing tasks such as CSI estimation and beamforming are centralized in the AAU, we propose a distributed implementation of these functions in our Collective Array, mediated by a {\it pre-fronthaul} network that aggregates signals from the individual array elements which themselves have some minimal computational capabilities. The AAU in the 5G model is replaced by the array processor in our Collective Array. Our work is premised on the assumption that integrated MIMO arrays controlled by monolithic AAUs are fundamentally limited in their scalability. The computational burden on the array processor in our Collective Array is significantly smaller than that of the AAU in the 5G model because of our requirement that the array processing must be scale-independent.

\section{Scale-Free Beamforming} \label{sec:icalg}

We start by noting that the zero-forcing weight matrix in (\ref{eq:zf}) satisfies the following optimization assuming that the channel matrix $\mbH$ has full column rank \cite{tse2005wireless}:
\begin{align}
\mbZ &= \argmin_{\mbG \in \mathbb{C}^{N\times M}} \norm{\mbG}_F,~ \mathrm{subject~to}~ \mbG^H \mbH = \mathbb{I}_M \label{eq:opt1}
\end{align}
where $\norm{\mbG}_F=\sqrt{\mbox{trace}(\mbG^H\mbG)}$ is the Frobenius norm of the  $\mbG$.  We now describe an algorithm for a Collective Array that iteratively calculates a sequence of $N \times M$ weight matrices $\mbG[k]$ that converges to the zero-forcing matrix $\mbZ$.

\subsection{ Iterating to Optimality} \label{scons}

Given $\mbG[k-1]$, we define the $N\times (M+1)$ matrix 
\begin{equation}\label{Gtilde}
	\tilde{\mbG}[k]=[\mbG[k-1]~~\mbw[k]]
\end{equation}
where $\mbw[k]\in \mC^N$ is a random vector with independent entries in $CN(0,1)$. The algorithm finds the updated matrix $\mbG[k]$ by restricting the search in \eqref{eq:opt1} to matrices whose columns are in the range space $\mcR(\tilde{\mbG}[k])$ of $\tilde{\mbG}[k]$. As the range space of a matrix contains all its columns, this becomes,
\begin{align}
	\mbG[k] &= \argmin_{ \mcR( \mbG ) \subset \mcR(\tilde{\mbG}[k]) } \norm{\mbG}_F,~ \mbox{subject to } \mbG^H \mbH = \mathbb{I}_M \label{eq:opt2}
\end{align}
 Note that the constraint $\mcR( \mbG ) \subset \mcR(\tilde{\mbG}[k])$ is equivalent to requiring that $\mbG[k] = \tilde{\mbG}[k] \tilde{\mbR}$ for some matrix $\tilde{\mbR} \in \mC^{M+1 \times M}$. Therefore the $n$-th row of $\mbG[k]$ can be expressed solely in terms of the $n$-th row of $\tilde{\mbG}[k]$ and thus can be evaluated locally at array element $n$ given the matrix $\tilde{\mbR}$ which is common to all array elements. This observation will be crucial for the distributed implementation of the optimization \eqref{eq:opt2} in a Collective Array. A formal solution to \eqref{eq:opt2} can be written down as follows.
\begin{lemma} \label{lemma:opt2}
Assume $\mbtG[k]$ has full column rank. Then under \eqref{Gtilde}, the optimal $\mbG[k]$ defined in \eqref{eq:opt2} is given by 
\begin{align}
	\mbG[k]&=	\mbtG[k](\mbtG[k]^{H}\mbtG[k])^{-1}\mbtG[k]^{H}\mbH\notag\\
	\times &\left (\mbH^{H}\mbtG[k](\mbtG[k]^{H}\mbtG[k])^{-1}\mbtG[k]^{H}\mbH\right )^{-1}.\label{G[k]}
\end{align}
Further, 
\begin{equation}\label{GkH}
	\mbG^H[k]\mbH=
		\mI,
\end{equation}
\begin{equation}\label{GTH}
	\mbtG^H[k]\mbH=\begin{bmatrix}
		\mI\\\mbw^H[k]\mbH
	\end{bmatrix}
\end{equation}
and $\mbG[k]$ has full column rank.
\end{lemma}
\begin{proof}
The proof of \eqref{G[k]} is in Section \ref{sec:opt2}. Equations \eqref{GkH} and \eqref{GTH} are readily verified as consequences of \eqref{G[k]} and the former in turn implies that  $\mbG[k]$ has full column rank.
\end{proof}
	
As $\mcR(\tilde{\mbG}[k])$ contains all columns of $\mbG[k-1]$ and $\mbG[k-1]^H\mbH=\mathbb{I}_M$, (\ref{eq:opt2}) guarantees that $\norm{Z}_F\leq \norm{\mbG[k]}_F \leq \norm{\mbG[k-1]}_F$. We will show in the sequel that repeated evaluation of the restricted optimization \eqref{eq:opt2} with random $\mbw[k]$ leads to $\mbG[k]$  converging to $\mbZ$ with probability 1.
			
\subsection{Beamforming by Iterative Optimization} \label{sec:algo1}

The preceding observations yield the following procedure for the iterative computation of the zero-forcing matrix $\mbZ$. We will later present a {\it distributed algorithm} that performs these computations within the constraints of a Collective Array as defined in Section \ref{sdimp}.

\noindent {\bf Initialization.} We first seek to find an initial matrix $\mbG[0]$ that satisfies the constraint that $\mbG^H[0] \mbH \equiv \mathbb{I}_M$. Choose a random $N \times M$ weight matrix $\tilde{\mbG}$ with iid elements $\tilde{g}_{n,m} \sim CN(0,1)$. Define the $M \times M$ matrix $\mbY = \tilde{\mbG}^H \mbH$ which represents the inner products of the columns of the weight matrix $\tilde{\mbG}$ and channel matrix $\mbH$. Then we initialize as:
\begin{align}
\mbG[0] &\doteq \tilde{\mbG} \left( \mbY^{-1} \right)^H \label{eq:initweights} 
\end{align}
By construction, we have $\mbG^H[0] \mbH = \mathbb{I}_M$. We will later show how $\mbY$ can be found using  aggregate processing.

\noindent {\bf Iterative Update.} On iteration $k$, define an $N \times 1$ random weight vector $\mbw[k]$ with iid standard complex Gaussian elements. We now define the {\it whitened} weights $\mbw^\perp[k]$ by decorrelating $\mbw[k]$ from the channel vectors $\mbh_m$:
\begin{align}
\mbw^\perp[k] &\doteq \mbw[k] - \mbG[k-1] \mby[k] \nonumber \\
\text{where}~\mby^H[k] &\doteq \mbw^H[k] \mbH \label{eq:defs}
\end{align}
By construction, we have 
\begin{align}
	(\mbw^\perp)^H \mbH&=\mbw^H[k]\mbH-\mby^H[k]\mbG^H[k-1]\mbH\notag\\
	&=\mbw^H[k]\mbH-\mby^H[k] \equiv 0. \label{perpprod}
\end{align}
as  $\mbG^H[k-1] \mbH = \mathbb{I}_M$. The following result is key to our proposed implementation.

\begin{lemma} \label{lemma:iterative_update_equivalence}
If $\mbG^H[k-1]\mbH = \mathbb{I}_M$, then  the optimal solution to \eqref{eq:opt2} in \eqref{G[k]} can be equivalently written as:
\begin{align}
\mbG[k] &= \left(\mathbb{I}_N - \frac{\mbw^\perp[k] (\mbw^\perp)^H[k]}{\norm{\mbw^\perp[k]}^2}  \right) \mbG[k-1] 
    \label{eq:iciter}
\end{align}
\end{lemma}
\begin{proof}
See Section \ref{sec:iterative_update_equivalence}.
\end{proof}

Note that (\ref{eq:iciter}) guarantees that $\mbG^H[k] \mbH \equiv \mathbb{I}_M$ provided that $\mbG^H[k-1] \mbH \equiv \mathbb{I}_M$. The following definitions of the cross-correlation (row) vector $\mrho[k]$ and the correlation matrix $C_\mbG[k]$ will be useful in the sequel:
\begin{align}
\mrho[k] \doteq (\mbw^\perp[k])^H \mbG[k-1],~C_\mbG[k] &\doteq \mbG^H[k] \mbG[k] \label{eq:corrdefs}
\end{align}
Then \eqref{eq:iciter} can be rewritten as:
\begin{align}
\mbG[k] &= \mbG[k-1] - \frac{\mbw^\perp[k] \mrho[k]}{\norm{\mbw^\perp[k]}^2}  
    \label{eq:iciter2}
\end{align}

\subsection{Steering the Hive} \label{sdimp}

Recall that the array processor cannot compute quantities such as $\mbG[k]\in \mC^{N\times M}$ that grow with $N$, but can compute {\it aggregate} quantities such as $C_\mbG[k] \equiv \mbG^H[k]\mbG[k]\in \mC^{M\times M}$ that may grow with $M$. All computations required for the algorithm in Section \ref{sec:algo1} are described below.

\noindent {\bf Initialization: Computation of $\mbG[0]$ and $C_\mbG[0]$}  

\begin{enumerate}
\item The array element $n$ chooses an iid random set of $M$ complex weights $\tilde{g}_{m',m} \sim CN(0,1),~m'=1 \dots M'$ which makes up the row $\tilde{\mbg}_{m'}$ of the weight matrix $\tilde{\mbG}$. These weights are then used to synthesize and send a sequence of $M$ aggregate signals $\mby(t) = \mbtG^H \mbr(t) \equiv \tilde{\mbG}^H \mbH \mbs(t)$ to the array processor. The aggregate inner-product matrix $\tilde{\mbG}^H \tilde{\mbG}$ is also calculated by the array pre-fronthaul and sent to the array processor.

\item The array processor estimates the matrix of channel inner-products $\mbY \equiv \tilde{\mbG}^H \mbH$ using, for instance, a known pilot sequence contained in the transmitted signals $s_{m}(t)$ as described in Section \ref{sec:aggex}. The {\it aggregate matrix} $\mbY^{-1}$ from \eqref{eq:initweights} is then computed and broadcast as feedback to the array elements. The array processor also calculates $C_\mbG[0]$ from (\ref{eq:corrdefs}).

\item Each element $n$ computes its initial weights  as:
\begin{align}
\mbg_n[0] &= \tilde{\mbg}_n \left( \mbY^{-1} \right)^H  \label{eq:distinit}
\end{align}
where $\mbg_n[0],~\tilde{\mbg}_n$ denote the $n$-th row of $\mbG[0],~\tilde{\mbG}$ respectively, containing the weights applied by element $n$ to its signal $r_n(t)$.

\end{enumerate}

\noindent Note that (\ref{eq:distinit}) computes $\mbG[0]$ as defined in (\ref{eq:initweights}).

\noindent {\bf Iterative Update of $\mbG[k]$ and $C_\mbG[k]$} 

\begin{enumerate}
\item Each array element $n$ chooses a random number $w_n \sim CN(0,1),~m=1 \dots M$ from a complex Gaussian distribution. The array elements then synthesize and send an {\it aggregate signal} $y_k(t) \doteq \sum_{n=1}^N w_n^* r_n(t) \equiv \mbw^H \mbr(t)$ to the array processor.

\item The array pre-fronthaul calculates the {\it aggregate vector} $\mbw^H[k] \mbG[k-1]$, the {\it aggregate matrix} $C_\mbG[k-1] = \mbG^H[k-1] \mbG[k-1]$ and the {\it aggregate variable} $\norm{\mbw[k]}$ and sends them to the array processor.


\item The array processor estimates $\mby[k]$ from (\ref{eq:defs}) by measuring the gains $y^*_m[k]=\mbw^H[k] \mbh_m$ using known pilot signals from each of the $M$ transmitters.

\item The array processor also calculates the vector $\mrho[k] \equiv \left( \mbw^\perp[k] \right)^H \mbG[k-1]$ and the number $\norm{\mbw^\perp[k]}$ both of which can be calculated using the array processor information available to it as:
\begin{align}
\mrho[k] & \equiv \mbw^H[k] \mbG[k-1] - \mby^H[k] C_\mbG[k-1]
\end{align}

\item The array processor sends the two {\it aggregate vectors} $\mby[k],~\mrho[k]$ as well as the number $\norm{\mbw^\perp[k]}$ as aggregate feedback to the array elements.

\item The array element $n$ evaluates the $n$-th element of $\mbw^\perp[k]$ according to (\ref{eq:defs}), and $\mbg_n[k]$, the $n$-th row of $\mbG[k]$ according to (\ref{eq:iciter}) as:
\begin{align}
w^\perp_n[k] &=w_n[k]-\mbg_n[k-1] \mby[k] \nonumber \\
\mbg_n[k] &= \mbg_n[k-1] - \frac{w^\perp_n[k] \mrho[k]}{\norm{\mbw^\perp[k]}^2}
 \label{eq:icupdate2}
\end{align}

\end{enumerate}

\noindent Equation (\ref{eq:icupdate2}) shows that node $n$ can calculate $\mbg_n[k]$ using only knowledge of its own local weights $\mbg_n[k-1],~w_n[k]$ along with the feedback {\it aggregate information}: (a) $\mby[k]$, (b) $\mrho[k]$ and (c) $\norm{\mbw^\perp[k]}$.

\section{Convergence} \label{sec:props}

We will now demonstrate several convergence properties of the iterative beamforming algorithm described in Section \ref{sec:algo1} by proving that two different measures of convergence error each asymptotically vanish.

First, in Section \ref{swp1} we provide a deterministic analysis to show that under a classical persistent excitation (p.e.) condition, a dual error measure derived from \eqref{eq:zf} vanishes. With iid $\mbw[k]$, this p.e. condition holds with probability 1 (w.p.1) and  thus convergence of \eqref{G[k]} is w.p.1. To understand this dual error, observe that from  Definition \eqref{eq:zf}, there holds:
\begin{align}
\mbZ(\mbZ^{H}\mbZ)^{-1}
	&=\mbH. \label{dual}
\end{align}
Thus as $\mbG[k]$ is an estimate of $\mbZ$, with 
\begin{equation}\label{S}
	\mbS[k]=\mbG[k](\mbG^H[k]\mbG[k])^{-1},
\end{equation} 
we will show that the dual estimation error defined as
\begin{equation}\label{D}
	\mbD[k]=\mbS[k]-\mbH
\end{equation}
converges to zero.

We will then supplement this deterministic analysis with a stochastic analysis of the natural estimation error:
\begin{equation}\label{errnat}
	\mbDD[k] = \mbG[k] - \mbZ.
\end{equation}

\subsection{Strong Convergence under Persistent Excitation in the Noise Free Case}\label{swp1}

We start by formalizing a set of assumptions including the key p.e. assumption whose validity will be discussed after its presentation.

\begin{assumption} \label{amain}
	The matrix $\mbtG[k]$ in  \eqref{Gtilde} has full column rank $M+1$ for all $k$. 
	In fact there exists a positive $\beta$ such that for all $k$
	\begin{equation}\label{beta}
		\beta \mI \preceq \mbtG^H[k]\mbtG[k].
	\end{equation}
	Further, the sequence $\mbw[k]$ is persistently exciting (p.e.) i.e.  there is a $T$ and positive constants $\alpha_i$ such that for all $k$,
	\begin{equation}\label{pe}
		\alpha_1\mI \preceq \sum_{i=k}^{k+T}\mbw[k]\mbw^H[k]\preceq \alpha_2\mI .
	\end{equation}
\end{assumption}
Observe  \eqref{pe} holds w.p.1 with $T=N-1$ if the elements of $\mbw[k]$ are i.i.d. complex Gaussian. Further $\mbG[0]$ from \eqref{eq:initweights} has full column rank w.p.1, and so from Lemma \ref{lemma:opt2} do $\mbG[k]$,  $\mbtG[k]$ for all $k$. The following intermediate lemma proved in the appendix shows that $\|\mbG[k]\|_F$ is non-increasing.

\begin{lemma}\label{lerror}
	Under Assumption \ref{amain} consider \eqref{G[k]}, \eqref{S} and \eqref{D}. 
	Define
	\begin{align}\label{schur}
		s[k]&=	\|\mbw[k]\|^2-\mbw^H[k] \mbG[k-1](\mbG^H[k-1]\mbG[k-1])^{-1}\notag\\
		\times &\mbG^H[k-1]\mbw[k].
	\end{align}
	Then for all $k$ there holds,
\begin{align}
		(\mbG^H[k]\mbG[k])^{-1}&=(\mbG^H[k-1]\mbG[k-1])^{-1}\notag\\
		&+\dfrac{\mbD[k]\mbw[k]\mbw^H[k]\mbD^H[k]}{s[k]}\label{Supdate}
\end{align}
Further, there  are $\delta_i>0$ such that for all $k$
\begin{equation}\label{delta}
	\delta_1\leq s[k] \leq \delta_2.
\end{equation}
\end{lemma}
 We now prove the  main result of this section.
\begin{theorem}\label{tmain}
	Under Assumption \ref{amain} consider \eqref{G[k]}, \eqref{S} and \eqref{D}. Then the dual estimation error obeys:
	\[ 
\lim_{k \to \infty}	\mbD_k=0.
	 \]
\end{theorem}
\begin{proof}
	With some abuse of terminology let us call a sequence of matrices $\mbA_k$,  non-decreasing  if $\mbA_k\preceq \mbA_{k+1}$. In view of Lemma \ref{lerror}, $\mbG^H[k]\mbG[k]$ is non-increasing. As the Frobenius norm of $\mbG[k]$ is lower bounded by that of $\mbZ$, it follows that $\mbG[k]$ and hence $\mbD[k]$ converge i.e. there is a $\mbD^*$
 such that 
\begin{equation}\label{Ds}
	\lim_{k \to \infty}\mbD[k]=\mbD^*.
\end{equation}
	Thus for every $\epsilon>0$ there is a $K^*$ such that 
	for all $k>K^*$
	\begin{equation}\label{Dconv}
		\|\mbD[k]-\mbD^*\|_F\leq \epsilon.
	\end{equation}
	Also from \eqref{Supdate}
	  there exists a $C$ such that for all $K$ and unit $\mbu\in \mC^N$
	\[ C\geq \sum_{k=0}^K\dfrac{\mbu^H\mbD[k]\mbw[k]\mbw^H[k]\mbD^H[k]\mbu}{s[k]}. \]
From \eqref{delta}, 
	\begin{equation} \label{l1}
		C\delta_2\geq \sum_{k=0}^K\mbu^H\mbD[k]\mbw[k]\mbw^H[k]\mbD^H[k]\mbu.
	\end{equation}
On the other hand, from \eqref{pe} and \eqref{Dconv}, for all $i>K^*$, defined above,
\begin{align*}
&\sum_{k=i}^{i+T}\mbu^H\mbD[k]\mbw[k]\mbw^H[k]\mbD^H[k]\mbu\\
&=\sum_{k=i}^{i+T}\mbu^H\mbD^*\mbw[k]\mbw^H[k]\mbD^{*H}\mbu\\
&+\sum_{k=i}^{i+T}\mbu^H(\mbD[k]-\mbD^*)\mbw[k]\mbw^H[k](\mbD^H[k]-\mbD^{*H})\mbu\\
&\geq \alpha_1\|\mbD^{*H}\mbu\|^2_2-\alpha_2T\epsilon^2.
\end{align*}
Thus for \eqref{l1} to hold, for every unit $\mbu$ and $\epsilon>0$
\[ 
\|\mbD^{*H}\mbu\|^2_2\leq \dfrac{\alpha_2T}{\alpha_1}\epsilon^2.
 \]
This must mean that for all unit $\mbu\in \mC^N$
\[ 
\lim_{k \to \infty} \mbD^{*H}\mbu=0,
 \]
i.e. in \eqref{Ds}, $\mbD^*=0.$
\end{proof}

\subsection{Mean-Square Convergence in the Noise-free Case} \label{sec:convanal}

In this section we work with the natural estimation error $\mbDD[k]$ as defined in \eqref{errnat}. We start with the following simple property.
\begin{lemma} \label{lemma:ortho1}
For any matrix $\mbG[k]$ that satisfies $\mbG^H[k]\mbH = \mathbb{I}_M$, the range space $\mcR(\mbDD[k])$ of $\mbDD[k]$ is orthogonal to the range space $\mcR(\mbZ)$ of $\mbZ$ at all times:
\begin{align}
\mbDD^H[k] \mbZ &\equiv 0,~\forall k
\end{align}
\end{lemma}

\begin{proof}
First consider $\mbDD^H[k] \mbH \equiv \mbG^H[k] \mbH - \mbZ^H \mbH \equiv 0$. Since the range spaces of $\mbZ,~\mbH$ are identical by definition, the lemma immediately follows.
\end{proof}

Define $\mcH$ and $\mcHp$ as the range space of channel matrix $\mbH$ and its orthogonal complement respectively:
\begin{align}
\mcH &\doteq \mcR(\mbH) = \{ \mby \in \mC^N \mid \mby = \mbH \mbx \text{ for some } \mbx \in \mC^M \} \nonumber \\
\mcHp &\doteq \{ \mbz \in \mC^N \mid \mbH^H \mbz = \mathbf{0} \}
\end{align}
Thus we have $\mbZ \in \mcH$ and $\mbDD[k] \in \mcHp,~\forall k$ which leads to the following simple observation.
\begin{corollary} \label{cor:ortho1}
For any matrix $\mbG[k]$ that satisfies $\mbG^H[k]\mbH = \mathbb{I}_M$, the Frobenius norm of $\mbG[k]$ can be written in the form of a Pythagorean Theorem:
\begin{align}
\norm{\mbG[k]}_F^2 &= \norm{\mbZ}_F^2 + \norm{\mbDD[k]}_F^2 \label{eq:pyth}
\end{align}
\end{corollary}
\begin{proof}
This is a simple consequence of Lemma \ref{lemma:ortho1}:
\begin{align*}
\norm{\mbG[k]}_F^2 &= \tr{\mbG^H \mbG} \equiv \tr{ \left( \mbZ + \mbDD[k] \right)^H \left( \mbZ + \mbDD[k] \right) } \\
	&= \tr{ \mbZ^H \mbZ} + \tr{ \mbDD^H[k] \mbDD[k] } + 2 \Re \left( \tr{ \mbDD^H[k] \mbZ } \right) 
\end{align*}
Setting $\mbDD^H[k] \mbZ \equiv 0$ gives (\ref{eq:pyth}).
\end{proof}

Thus the algorithm in Section \ref{sec:algo1} that minimizes $\norm{\mbG[k]}$ at each step, can equivalently be thought of as minimizing $\norm{\mbDD[k]}$. Define $\mbP[k]$ as the projection matrix in (\ref{eq:iciter}):
\begin{align}
\mbP[k] &= \mathbb{I}_N - \frac{\mbw^\perp[k] (\mbw^\perp)^H[k]}{\norm{\mbw^\perp[k]}^2} 
    \label{eq:Pk}
\end{align}

\begin{lemma}[Single-step Expectation] \label{lemma1}
Consider a random vector $\mbw \in \mC^N$ with iid standard complex Gaussian elements and let $\mbw^\perp$ be the projection of $\mbw$ into $\mcHp$ i.e. the projection of $\mbw$ orthogonal to $\mcH$, Further let $\mbP$ be the random projection orthogonal to the one-dimensional subspace defined by $\mbw^\perp$. Given any $M' \times N$ matrix $\mbDD$ with range space in $\mcHp$ and arbitrary $M'$, the expected squared Frobenius norm of the projected matrix $\mbP \mbDD$ is given by:
$$ \E \left[ \norm{\mbP\mbDD}_F^2 \right] = \left(1 - \frac{1}{N-M}\right) \norm{\mbDD}_F^2 $$
\end{lemma}

\begin{proof}
Let $\mbv \doteq \frac{\mbw^\perp}{\norm{\mbw^\perp}}$ be the unit vector in the direction of the random vector $\mbw^\perp$. By the definition of the Frobenius norm and the linearity of expectation, we can decompose the total expectation into the sum of expectations for each column:
$$E\left[ \|\mbP \mbDD \|_F^2 \right] = E\left[ \sum_{j=1}^{M'} \|\mbP\mbDD_j\|^2 \right] = \sum_{j=1}^{M'} E\left[ \|\mbP\mbDD_j\|^2 \right]$$
We analyze the expectation for a single, arbitrary column $\mbDD_j$ of $\mbDD$. The vector $\mbP\mbDD_j$ is the projection of $\mbDD_j$ onto the subspace orthogonal to $\mbv$. This projection can be written as:
$$\mbP\mbDD_j = (\mathbf{I} - \mbv\mbv^H)\mbDD_j = \mbDD_j - \mbv(\mbv^H \mbDD_j)$$
Noting that $\mbP\mbDD_j$ and $\mbv(\mbv^H \mbDD_j)$ are orthogonal and $\mbv$ is a unit vector, we have:
\begin{align}
E\left[ \|\mbP\mbDD_j\|^2 \right] &= \|\mbDD_j\|^2 - E\left[ |\mbv^H \mbDD_j|^2 \right] \label{eq:expnorm1}
\end{align}
From the rotational symmetry of $\mbv$ on the unit sphere in $\mcHp$, we have:
$$E\left[ |\mbv^H \mbDD_j|^2 \right] = \frac{\|\mbDD_j\|^2 }{\dim(\mcHp)} = \frac{\|\mbDD_j\|^2}{N-M}$$
Substituting this result back into (\ref{eq:expnorm1}), and summing over all $M'$ columns we get:
\begin{align*}
E\left[ \|\mbP\mbDD\|_F^2 \right] &=  \left(1 - \frac{1}{N-M}\right) \|\mbDD\|_F^2
\end{align*}
This completes the proof.
\end{proof}

We will now collect the definitions above into a formal assumption:
\begin{assumption}[Formal Conditions] \label{formal}
Let $\{\mathbf{w}[k]\}_{k=1}^\infty$ be a sequence of independent and identically distributed (i.i.d.) random vectors in $\mC^N$. For each $k$, let $\mbv[k]$ be the normalized projection of $\mathbf{w}[k]$ onto $\mcHp$. This generates a sequence of i.i.d. random unit vectors $\{\mbv[k]\}_{k=1}^\infty$ uniformly distributed on the unit sphere within $\mcHp$. The corresponding sequence of random projection matrices is given by $\mbP[k] = \mathbf{I} - \mbv[k]\mbv[k]^H$. Let $\mbDD[0] \in \mC^{N \times M'}$ be an initial matrix whose columns lie entirely within the subspace $\mcHp$. Define a matrix sequence generated by the recurrence relation:
 \begin{align}
 \mbDD[k] &= \mbP[k] \mbDD[k-1] \quad \text{for } k \geq 1 \label{eq:dproj}
 \end{align}
 \end{assumption}
 
\begin{lemma}[Sequential Expectation] \label{lemma2}
Under Assumption \ref{formal}, the expected squared Frobenius norm of the matrix sequence $\{\mbDD[k]\}$ follows the recurrence relation:
\begin{align}
\E\left[ \|\mbDD[k]\|_F^2 \right] &= \left(1 - \frac{1}{N-M}\right) \E\left[ \norm{\mbDD[k-1}_F^2 \right]
\end{align}
\end{lemma}

\begin{proof}
We apply the law of total expectation conditioning on the random matrix $\mbDD[k-1]$ to the definition of $\mbDD[k]$:
$$ E\left[ \|\mbDD[k]\|_F^2 \right] = E\left[ E\left[ \|\mbP[k]\mbDD[k-1]\|_F^2 \mid \mbDD[k-1] \right] \right] $$

Because the columns of $\mbDD[k-1]$ lie in $\mcHp$, we can directly apply Lemma \ref{lemma1} to the inner expectation to get:
$$E\left[ \|\mbDD[k]\|_F^2 \right] = \left(1 - \frac{1}{N-M}\right) E\left[ \norm{\mbDD[k-1]}_F^2 \right] $$
This proves the recurrence relation.
\end{proof}

\begin{corollary}[Closed-Form Expectation] \label{cor:conv2}
By unrolling the recurrence relation from Lemma \ref{lemma2}, we obtain a closed-form expression for the expected norm at step $k$:
\begin{align}
\E \left[ \norm{\mbDD[k]}_F^2 \right] &= \left(1 - \frac{1}{N-M}\right)^k \norm{\mbDD[0]}_F^2 \label{eq:conv1}
\end{align}
\end{corollary}

{\bf Remark.} For the very special case of $N=M+1$, convergence is immediate i.e. $\norm{\mbDD[1]}=0$ in expectation. On the other extreme, for $N-M \gg 1$, (\ref{eq:conv1}) can be written as:
\begin{align}
\E \left[ \norm{\mbDD[k]}_F^2 \right] &\approx \left( \norm{\mbDD[0]}_F^2 \right) e^{-\frac{k}{N-M} } \label{eq:conv2}
\end{align}
Thus, the convergence is exponentially fast, but for large arrays, the ``half-life'' of the exponential increases linearly with array size $N$.

\subsection{Almost-Sure Convergence in the Noise-free Case} \label{sec:as_conv}

Building upon the mean-square convergence established in Section \ref{sec:convanal}, we now prove that the algorithm converges almost surely.

\begin{theorem}[Almost Sure Convergence] \label{thm:as_conv}
Under Assumption \ref{formal}, the Frobenius norm \(\norm{\mbDD[k]}_F^2\) converges to $0$ with probability 1 as \(k \to \infty\). Consequently, the weight matrix \(\mbG[k]\) converges to the zero-forcing matrix \(\mbZ\) with probability 1.
\end{theorem}

\begin{proof}
From Corollary \ref{cor:conv2}, the expected squared Frobenius norm of the error matrix at iteration \(k\) is given by:
\begin{align}
\E \left[ \norm{\mbDD[k]}_F^2 \right] &= \beta^k \norm{\mbDD[0]}_F^2 \label{eq:beta_decay}
\end{align}
where we define the decay rate \(\beta \doteq 1 - \frac{1}{N-M}\). Since the array size strictly exceeds the number of transmitters (\(N > M\)), it follows that \(0 \le \beta < 1\).

By Markov's Inequality, for any arbitrary \(\epsilon > 0\), the probability that the error norm exceeds this threshold at step \(k\) is bounded by:
\begin{align}
P\left( \norm{\mbDD[k]}_F^2 \ge \epsilon \right) &\le \frac{\E \left[ \norm{\mbDD[k]}_F^2 \right]}{\epsilon} = \frac{\beta^k \norm{\mbDD[0]}_F^2}{\epsilon} \label{eq:markov_bound}
\end{align}

Summing these probabilities over all iterations \(k\) yields:
\begin{align}
\sum_{k=1}^\infty P\left( \norm{\mbDD[k]}_F^2 \ge \epsilon \right) &\le \frac{\norm{\mbDD[0]}_F^2}{\epsilon} \sum_{k=1}^\infty \beta^k
\end{align}
Because \(\beta < 1\), the sum on the right-hand side is a convergent geometric series. Therefore, the sum is finite:
\begin{align}
\sum_{k=1}^\infty P\left( \norm{\mbDD[k]}_F^2 \ge \epsilon \right) &< \infty
\end{align}

By the first Borel-Cantelli lemma, if the sum of the probabilities of a sequence of events is finite, the probability that infinitely many of them occur is $0$. Thus:
\begin{align}
P\left( \norm{\mbDD[k]}_F^2 \ge \epsilon \text{ infinitely often} \right) &= 0
\end{align}
Since this holds for any \(\epsilon > 0\), we conclude that \(\norm{\mbDD[k]}_F^2 \to 0\), and consequently \(\mbG[k] \to \mbZ\) with probability 1.
\end{proof}

%

\subsection{Weight Decay under Noise} \label{sec:noise_collapse}

When the received signals are noisy, the whitened trial vector \(\mbw^\perp[k]\) is no longer perfectly orthogonal to the channel matrix \(\mbH\). Because the algorithm blindly enforces a geometric projection orthogonal to this noisy vector, it permanently removes valid degrees of freedom from the weight matrix. We now formally prove that this sequence of corrupted projections causes the entire weight matrix to shrink while its columns $\mcH$ drift under a random walk in the channel subspace.

We begin by decomposing the weight matrix at iteration \(k-1\) into two orthogonal components: \(\mbG_{\mcH}[k-1] \in \mcH\) (the channel subspace) and \(\mbG_{\mcHp}[k-1] \in \mcHp\) (the null space). At initialization (\(k=0\)), we have \(\mbG_{\mcH}[0] = \mbZ\) and \(\mbG_{\mcHp}[0] = \mbDD[0]\). In the noise-free case, the iterative updates only affect the null-space component \(\mbG_{\mcHp}[0]\) of $\mbG[k]$, and thus \(\mbG_{\mcH}[k] = \mbZ\) for all $k$. This is no longer true in the presence of noise. Thus our previous decomposition in the noise-free case $\mbG[k] = \mbZ+\mbDD[k]$ is now generalized to:
\begin{align}
\mbG[k] &= \mbG_\mcH[k]+\mbG_\mcHp[k]
\end{align}
However, the following simple relationship continues to hold in the presence of noise:
\begin{lemma} \label{lemma:norm_reduction}
The weight update in \eqref{eq:iciter} satisfies the following property for any arbitrary vector $\mbw^\perp[k]$:
\begin{align}
\norm{\mbG[k-1]}_F^2 - \norm{\mbG[k]}_F^2 &=  \frac{\norm{\mbG^H[k-1] \mbw^\perp[k]}^2}{\norm{\mbw^\perp[k]}^2} \label{eq:norm_reduction}
\end{align}
\end{lemma}
\begin{proof}
First we rewrite \eqref{eq:iciter} as:
\begin{align}
\mbG[k-1] &= \mbG[k] + \frac{\mbw^\perp[k] (\mbw^\perp[k])^H \mbG[k-1]}{\norm{\mbw^\perp[k]}^2} \label{eq:iciter3}
\end{align}
Note that for any arbitrary $\mbw^\perp[k]$, with $\mbG[k]$ defined as in \eqref{eq:iciter}, we have the orthogonality property that $(\mbw^\perp[k])^H \mbG[k] \equiv \mathbf{0}$. Evaluating the norm on both sides of \eqref{eq:iciter3} and using the orthogonality property above, gives \eqref{eq:norm_reduction}.
\end{proof}
Note that in the noise-free case, the norm reduction implied by Lemma \ref{lemma:norm_reduction} is concentrated entirely in the null-space component i.e, $\norm{\mbG[k-1]}_F^2 - \norm{\mbG[k]}_F^2 \equiv \norm{\mbDD[k-1]}_F^2 - \norm{\mbDD[k]}_F^2$ where as in the presence of noise, this ``leaks'' over partially into the channel-space component as well. We will now show that this leakage arises from the weight matrix $\mbG[k]$ undergoing a random walk under noise.

\begin{lemma}[Drift of the Weight Matrix] \label{lemma:noise_decay}
Under the iterative beamforming update \eqref{eq:iciter}, the zero-forcing constraint error $\mbG^H[k] \mbH - \mathbb{I}_M$ corresponding to the weight matrix \(\mbG[k]\) undergoes a random-walk under additive receiver noise:
\begin{align}
\mbG^H[k] \mbH - \mathbb{I}_M &=  \sum_{l=1}^k \mbv[l] \tilde\mbn^H[l]   \label{eq:decay}
\end{align}
where $\mbv[l]$ is a $M \times 1$ vector sequence and $\tilde\mbn[k]$ is an $M \times 1$ noise sequence.
\end{lemma}

\begin{proof}

We decompose the whitened weights $\mbw^\perp[k]$ into its true orthogonal component and the noise-driven perturbation that leaks into the channel subspace as:
\begin{align}
\mbw^\perp[k] &= \mbw^\perp_{\text{true}}[k] + \Delta\mbw[k] \label{eq:w_decomp}
\end{align}
where \(\mbw^\perp_{\text{true}}[k] \in \mcHp\) and \(\Delta\mbw[k] \in \mcH\). Assuming that the error term $\Delta\mbw[k]$ arises from the error in the measurement of $\mby[k]$ in \eqref{eq:defs} due to the thermal noise $\mbee(t)$ in \eqref{eq:rx}, we can write the noise contribution to $\mbw^\perp[k]$ as $\mbG[k-1] \mbn[k]$, where the $\mbn[k]$ is the noise in the measurement $\mby^H[k] = \mbw^H \mbH + \mbn^H[k]$. By definition, \(\Delta\mbw[k]\) is the projection of $\mbw^\perp[k]$ into the channel space $\mcH$. Noting that this projection operator is $\mbZ \mbH^H$, we have $\Delta\mbw[k] = \mbZ \mbH^H \mbw^\perp$. Putting all of this together, we have:
\begin{align}
\Delta\mbw[k] &= \mbZ \mbH^H \mbw^\perp \equiv \mbZ \left( \tilde\mbn[k] \right) \nonumber \\
\text{where}~\tilde\mbn[k] &\doteq \mbH^H \mbG[k-1] \mbn[k] \label{eq:noise_perturbation}
\end{align}

The channel-space component of the update equation \eqref{eq:iciter} can be written as:
\begin{align}
\mbG_\mcH[k] & = \mbG_\mcH[k-1] - \Delta\mbw[k] \frac{(\mbw^\perp)^H[k] \mbG[k-1]}{\norm{\mbw^\perp[k]}^2} \nonumber \\
	& = \mbG_\mcH[k-1] + \mbZ \left( \tilde\mbn[k] \mbv^H[k] \right) \label{eq:drift1} \\
	\text{where}~\mbv[k] &\doteq  -\frac{\mbG^H[k-1] \mbw^\perp[k] }{\norm{\mbw^\perp[k]}^2}  \nonumber
\end{align}
Taking the telescoping sum of \eqref{eq:drift1} and noting that $\mbG_\mcH[0] \equiv \mbZ$ because of the initialization \eqref{eq:initweights}, we get:
\begin{align}
\mbG_\mcH[k] & = \mbZ + \mbZ \sum_{l=1}^k \tilde\mbn[l]\mbv^H[l]  \label{eq:drift2}
\end{align}
Premultiplying both sides of \eqref{eq:drift2} by $\mbH^H$ and taking the Hermitian conjugate gives:
\begin{align}
\mbG^H_\mcH[k] \mbH & = \mathbb{I}_M + \sum_{l=1}^k \mbv[l] \tilde\mbn^H[l]   \label{eq:drift3}
\end{align}
Finally, noting that $\mbG^H_\mcH[k] \mbH \equiv \mbG^H[k] \mbH$ and rearranging \eqref{eq:drift3} yields the desired expression \eqref{eq:decay}.
\end{proof}

\begin{theorem}[Lower Bound on Expected Norm Reduction] \label{theorem:strict_reduction}
Assume the measurement errors \(\mbn[k] \sim \mathcal{CN}(\mathbf{0}, \sigma_n^2 \mathbb{I}_M)\) and trial vectors \(\mbw[k] \sim \mathcal{CN}(\mathbf{0}, \mathbb{I}_N)\) are independent zero-mean white Gaussian processes. Then the expected single-step energy reduction is lower-bounded by:
\begin{align}
&\frac { \E \left[ \norm{\mbG[k-1]}_F^2 - \norm{\mbG[k]}_F^2 \right] }{\norm{\mbG[k-1]}_F^2} \ge \kappa(\mbG[k-1]), \nonumber \\
& \text{where}~ \kappa(\mbG) \doteq \frac{\sigma_n^2 \norm{\mbG}_F^2}{M(N + M) D(\mbG) } > 0, \nonumber \\
D(\mbG) &=\left( \left(1 + \sigma_{\max}(\mbH) \norm{\mbG}_2\right)^2 + \sigma_n^2 \norm{\mbG}_2^2 \right) \label{eq:kappa_def}
\end{align}
\end{theorem}

\begin{proof}
From Lemma \ref{lemma:norm_reduction}, the single-step energy reduction is:
\begin{align}
\Delta E_k &\doteq \norm{\mbG[k-1]}_F^2 - \norm{\mbG[k]}_F^2 \nonumber \\
	&= \frac{\norm{\mbG^H[k-1] \mbw^\perp[k]}^2}{\norm{\mbw^\perp[k]}^2} \label{eq:exact_reduction_ratio}
\end{align}
For notational brevity, we denote \(\mbG \doteq \mbG[k-1]\). Recalling the definition of the computed trial vector from \eqref{eq:defs}, we write:
\begin{align}
\mbw^\perp[k] &= \mbw[k] - \mbG \mby[k] \nonumber \\
	&= \left(\mathbb{I}_N - \mbG \mbH^H\right)\mbw[k] - \mbG \mbn[k]
\end{align}
Define the composite vector \(\mbz \doteq \begin{bmatrix} \mbw[k] \\ \sigma_n^{-1} \mbn[k] \end{bmatrix} \in \mC^{N+M}\). Since \(\mbw[k]\) and \(\mbn[k]\) are mutually independent standard Gaussian vectors, \(\mbz \sim \mathcal{CN}(\mathbf{0}, \mathbb{I}_{N+M})\). Defining the block transformation matrix \(\mbT \doteq \begin{bmatrix} \mathbb{I}_N - \mbG \mbH^H & -\sigma_n \mbG \end{bmatrix} \in \mC^{N \times (N+M)}\), we express the trial vector as \(\mbw^\perp[k] = \mbT \mbz\).

Substituting this linear relation into \eqref{eq:exact_reduction_ratio} expresses both the numerator and denominator as quadratic forms of \(\mbz\):
\begin{align}
\norm{\mbw^\perp[k]}^2 &= \mbz^H \mbT^H \mbT \mbz \nonumber \\
\norm{\mbG^H \mbw^\perp[k]}^2 &= \tr{ (\mbG^H \mbT \mbz) (\mbG^H \mbT \mbz)^H } \nonumber \\
	&= \mbz^H \mbT^H \mbG \mbG^H \mbT \mbz
\end{align}
Applying the Rayleigh quotient upper bound to the denominator, we have for every non-zero realization of \(\mbz\):
\begin{align}
\mbz^H \mbT^H \mbT \mbz &\le \lambda_{\max}(\mbT^H \mbT) \norm{\mbz}^2 = \norm{\mbT}_2^2 \norm{\mbz}^2
\end{align}
By the triangle inequality and sub-multiplicativity of the spectral norm:
\begin{align}
\norm{\mbT}_2^2 &\le \norm{\mathbb{I}_N - \mbG \mbH^H}_2^2 + \sigma_n^2 \norm{\mbG}_2^2 \nonumber \\
&\le \left( 1 + \sigma_{\max}(\mbH) \norm{\mbG}_2 \right)^2 + \sigma_n^2 \norm{\mbG}_2^2 \doteq D
\end{align}
where \(D\) is strictly positive and deterministic conditioned for any non-zero \(\mbG\). Thus:
\begin{align}
\Delta E_k &\ge \frac{\mbz^H \left(\mbT^H \mbG \mbG^H \mbT\right) \mbz}{D \cdot \norm{\mbz}^2} \label{eq:ratio_bound_pointwise}
\end{align}

Taking the expectation, the normalized vector \(\frac{\mbz}{\norm{\mbz}}\) is uniformly distributed on the unit hypersphere in \(\mC^{N+M}\) by the rotational invariance of complex Gaussian vectors. Its expectation evaluates exactly to:
\begin{align}
\E\left[ \frac{\mbz^H \left(\mbT^H \mbG \mbG^H \mbT\right) \mbz}{\norm{\mbz}^2} \right] &= \frac{\tr{\mbT^H \mbG \mbG^H \mbT}}{N + M} \nonumber \\
& = \frac{\tr{\mbG \mbG^H \mbT \mbT^H}}{N + M}
\end{align}
Expanding \(\mbT \mbT^H\) yields:
\begin{align}
\mbT \mbT^H &= \left(\mathbb{I}_N - \mbG \mbH^H\right)\left(\mathbb{I}_N - \mbH \mbG^H\right) + \sigma_n^2 \mbG \mbG^H
\end{align}
Because \(\mbG \mbG^H \left(\mathbb{I}_N - \mbG \mbH^H\right)\left(\mathbb{I}_N - \mbH \mbG^H\right)\) is positive semi-definite, its trace is non-negative:
\begin{align*}
\tr{\mbT^H \mbG \mbG^H \mbT} &\ge \sigma_n^2 \tr{ \mbG \mbG^H \mbG \mbG^H } = \sigma_n^2 \norm{\mbG^H \mbG}_F^2
\end{align*}
Applying the Cauchy-Schwarz trace inequality to the \(M \times M\) matrix \(\mbG^H \mbG\) gives:
\begin{align}
\norm{\mbG^H \mbG}_F^2 &\ge \frac{1}{M} \left( \tr{\mbG^H \mbG} \right)^2 = \frac{1}{M} \norm{\mbG}_F^4
\end{align}

Substituting this lower bound into \eqref{eq:ratio_bound_pointwise} yields:
\begin{align}
\E\left[ \Delta E_k \right] &\ge \frac{\sigma_n^2 \norm{\mbG}_F^4}{M (N + M) D(\mbG, \mbH)} \equiv \kappa(\mbG) \norm{\mbG}_F^2
\end{align}
For any finite channel \(\mbH\) and non-zero weight matrix \(\mbG \neq \mathbf{0}\), \(\kappa(\mbG) > 0\), completing the proof.
\end{proof}

\begin{corollary}[Almost Sure Convergence to the Zero Matrix] \label{cor:as_zero}
Under the assumptions of Theorem \ref{theorem:strict_reduction}, the weight matrix \(\mbG[k]\) converges to the zero matrix with probability 1:
\begin{align}
\lim_{k \to \infty} \mbG[k] &= \mathbf{0} \quad \text{almost surely}.
\end{align}
\end{corollary}

\begin{proof}
Let \(X_k \doteq \norm{\mbG[k]}_F^2 \ge 0\). By Lemma \ref{lemma:norm_reduction}, \(X_k \le X_{k-1}\) holds pointwise at every step, so \(\{X_k\}_{k=0}^\infty\) is a bounded non-negative super-martingale. By Doob's martingale convergence theorem \cite{williams1991probability}, \(X_k\) converges almost surely to a finite random variable \(X_\infty \ge 0\), and by the monotone convergence theorem, \(\lim_{k \to \infty} \E[X_k] = \E[X_\infty]\).

Telescoping the expected total reduction yields:
\begin{align}
\sum_{k=1}^\infty & \E \left[ X_{k-1} - X_k \right] = \E[X_0] - \lim_{k \to \infty} \E[X_k] \nonumber \\
	&= \E[X_0] - \E[X_\infty] \le \E[X_0] < \infty.
\end{align}
Applying the law of total expectation to the lower bound from Theorem \ref{theorem:strict_reduction}, we have:
\begin{align}
\sum_{k=1}^\infty \E\left[ \kappa(\mbG[k-1]) X_{k-1} \right] &\le \sum_{k=1}^\infty \E\left[ X_{k-1} - X_k \right] < \infty.
\end{align}
By Tonelli's theorem \cite{williams1991probability}, this implies the sum of the non-negative terms converges almost surely:
\begin{align}
\sum_{k=1}^\infty & \kappa(\mbG[k-1]) X_{k-1} < \infty \quad \text{almost surely} \nonumber \\
\implies & \lim_{k \to \infty} \kappa(\mbG[k-1]) X_{k-1} = 0 \quad \text{a.s.}
\end{align}
From the definition of \(\kappa(\mbG)\) in \eqref{eq:kappa_def}, the product \(\kappa(\mbG)\norm{\mbG}_F^2\) is continuous in \(\mbG\) and strictly positive for all \(\mbG \ne \mathbf{0}\), vanishing if and only if \(\norm{\mbG}_F = 0\). Since \(X_k \to X_\infty\) almost surely, it follows that \(X_\infty = 0\) with probability 1. Hence, \(\lim_{k \to \infty} \mbG[k] = \mathbf{0}\) almost surely.
\end{proof}

\subsection{Periodic Renormalization} \label{sec:noise}

Lemma \ref{lemma:noise_decay} means that the zero-forcing constraint that is enforced upon initialization under our iterative beamforming algorithm gets degraded over time because of the noise-induced drift of the weight matrix $\mbG[k]$. Using the definitions in Section \ref{sec:noise_collapse}, we write the drift increment in $\mbG[k]$ as:
\begin{align*}
\Delta \mbG[k]&=-\mbG[k-1]  \left( \frac{ \mbn[k] \left(\mbw^\perp[k]\right)^H }{\norm{\mbw^\perp[k]}^2}  \right) \mbG[k-1] \\
&= \frac{-1}{\norm{\mbw^\perp[k]}^2} \underbrace{\left(\mbG[k-1] \mbn[k]\right)}_{\text{Column Vector ($N \times 1$)}} \underbrace{\left((\mbw^\perp[k])^H \mbG[k-1]\right)}_{\text{Row Vector ($1 \times M$)}}
\end{align*}
We note a couple of features of this drift process:
\begin{itemize}
\item {\bf Rank-1 Perturbation.} The drift increment is strictly a rank-1 matrix. This means that at any single iteration, the thermal noise does not corrupt the weight matrix in all directions isotropically; instead, it shears the matrix along a specific direction.
\item {\bf Subspace Containment.} The noise vector $\mbG[k-1] \mbn[k]$ lies {\it entirely within the current column space of $\mbG[k-1]$}. 
\item {\bf State-Dependent (Multiplicative) Random Walk.} In a standard random walk, the noise additions are independent of the current state. Here, the noise increment is bracketed on both sides by the current state $\mbG[k-1]$. This makes the drift a multiplicative, state-dependent stochastic process.
\end{itemize}

While a complete analysis of the dynamics of $\mbG[k]$ under this process seems intractable, we can effectively mitigate the effect of this drift on the iterative beamforming process by periodically reimposing the zero-forcing constraint $\mbG^H[k] \mbH = \mathbb{I}_M$. Specifically, suppose we measure $\mbY^H[k-1] \doteq \mbG^H[k-1] \mbH$. Then by setting $\mbG[k] = \mbG[k-1] \mbY^{-1}[k-1]$, we can guarantee $\mbG^H[k] \mbH \equiv \mathbb{I}_M$ while the range space remains the same i.e. $\mcR(\mbG[k]) \equiv \mcR(\mbG[k-1])$. This process is repeated every $K$ iterations. This periodic renormalization also allows the algorithm to adapt to time-varying channels.


\section{Numerical Results}\label{ssim}

\begin{figure}[htb]
  \centering
  \includegraphics[width=\columnwidth]{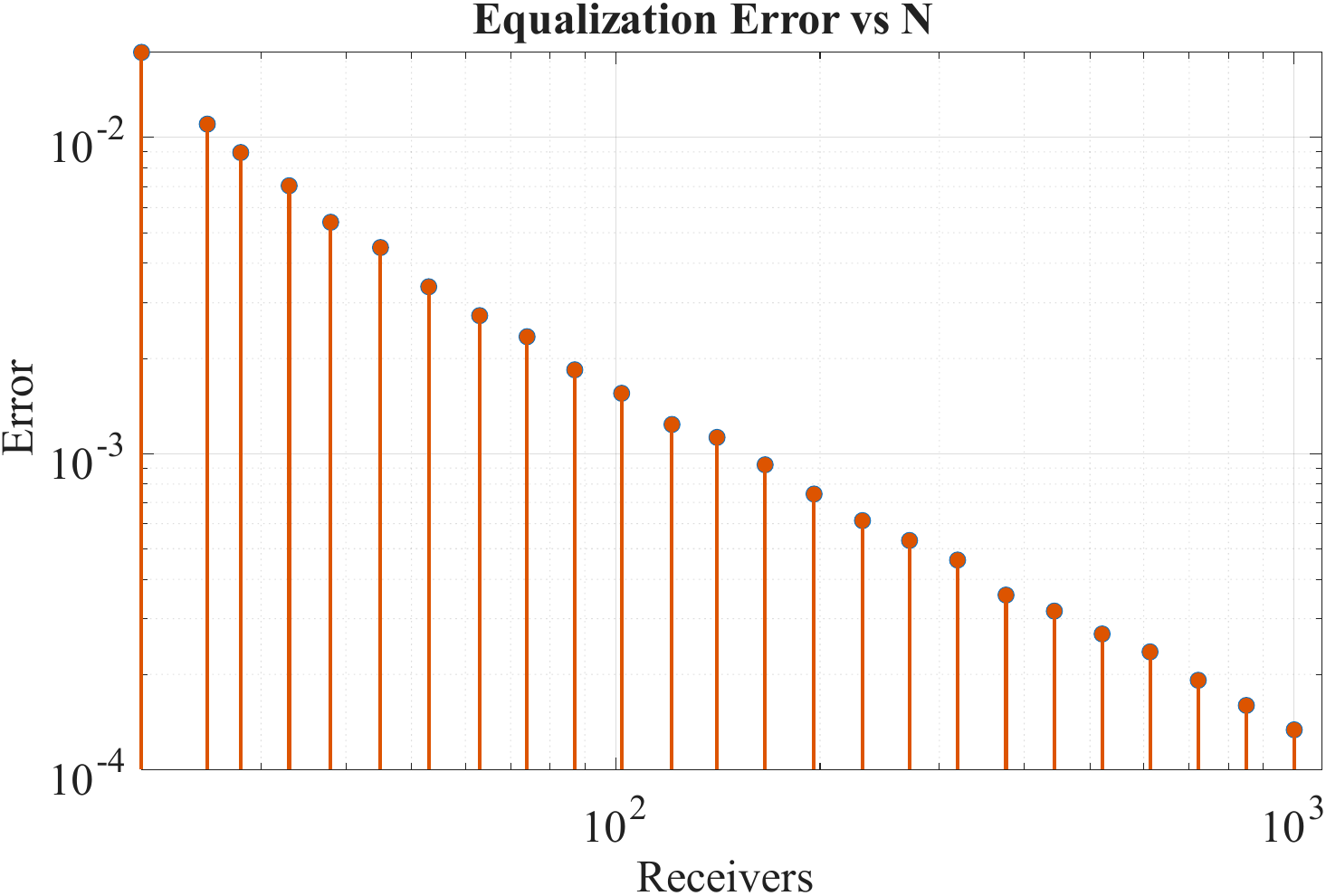}
  \vspace{-23pt}
  \caption{Equalization Error as a function of N with $M=10$ transmitters, $30$ dB SNR, re-imposed every $K=60$ Iterations and iid channel gains. The error is sampled the $5N^{th}$ iteration.}
  \label{fig:sim1}
\end{figure}

Figure \ref{fig:sim1} shows the equalization error $\|\mathbf{G}[k]^{H}\mathbf{r}(t)-\mathbf{s}(t)\|_2^{2}$ averaged over $1000$ simulations of the iterative beamforming algorithm in the presence of noise. In Fig.\ref{fig:sim1} we can see an exponential relationship between the convergence of error and the number of receivers. Specifically, we note that the error decreases from $\approx 1.5\times10^{-3}$ for $N=102$ to $ \approx 1.4\times10^{-4}$ for $N=1000$ i.e. a factor of $10$ decrease in error as $N$ increases by a factor of $10$. Overall, we see that the error decreases approximately as $\frac{1}{N}$.

\begin{figure}[h]
	\centering
	\includegraphics[width=\columnwidth]{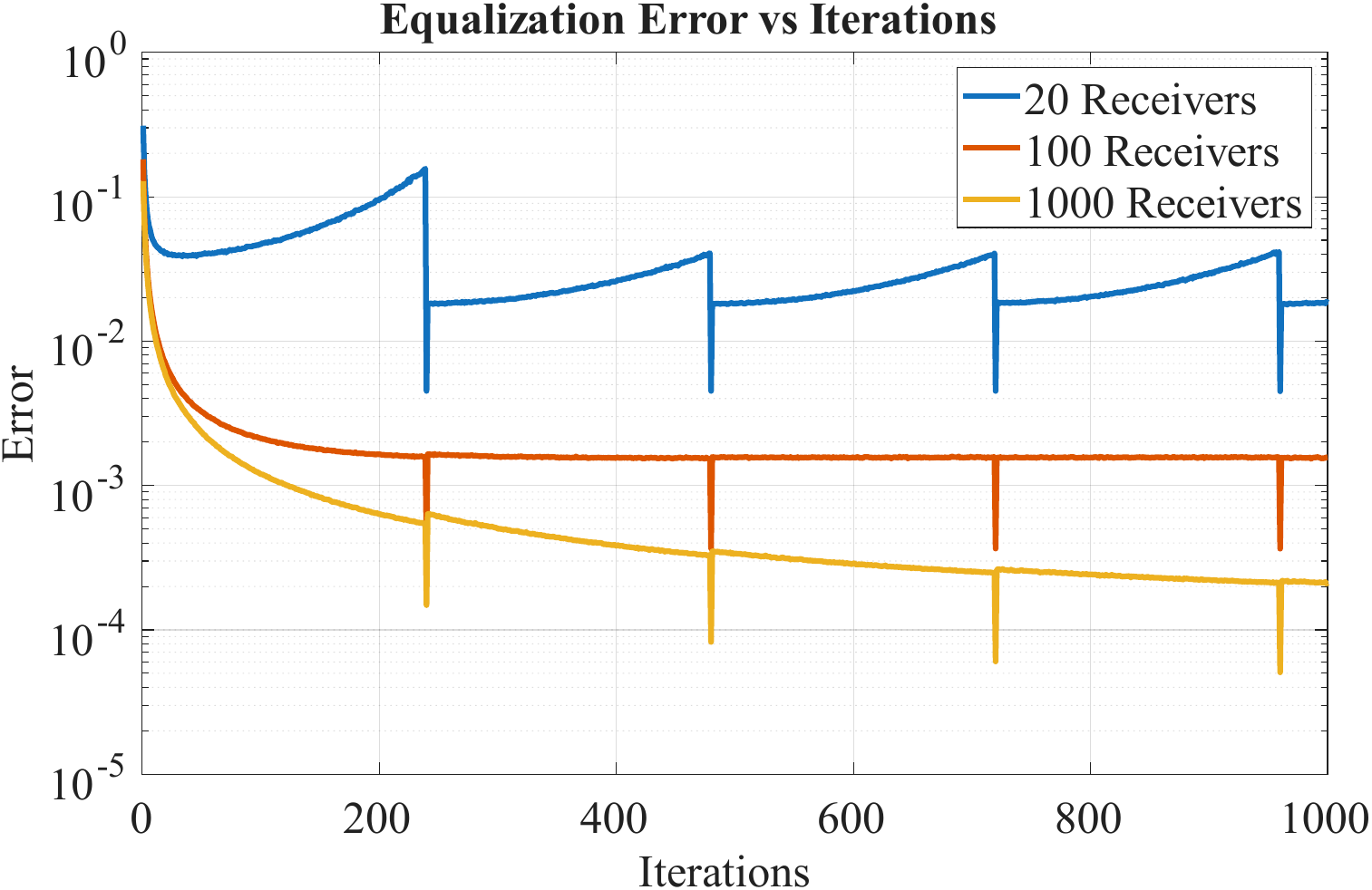}
	\vspace{-23pt}
	\caption{Equalization vs iterations with $30$ dB SNR, $M=10$ transmitters, re-imposed every $K=240$ iterations and iid channel gains for different array sizes $N$.}
	\label{fig:sim2}
\end{figure}

Figure \ref{fig:sim2} shows the beamforming error over the number of iterations for different values of $N$ with $M=10$. It can be seen that periodic re-imposition of the constraint $\mbG^H[k]\mbH=\mathbb{I}_M$ ensures robustness to noise by keeping the error at the noise floor for $N=100,1000$ and preventing the error from blowing up in the case of $N=20$. We also note that as the array grows, the renormalization interval $K$ can be increased without increase in error. Overall, both Figs. \ref{fig:sim1} and \ref{fig:sim2} show improved performance for larger array size $N$.

\begin{figure}[ht]
	\centering
	\includegraphics[width=\columnwidth]{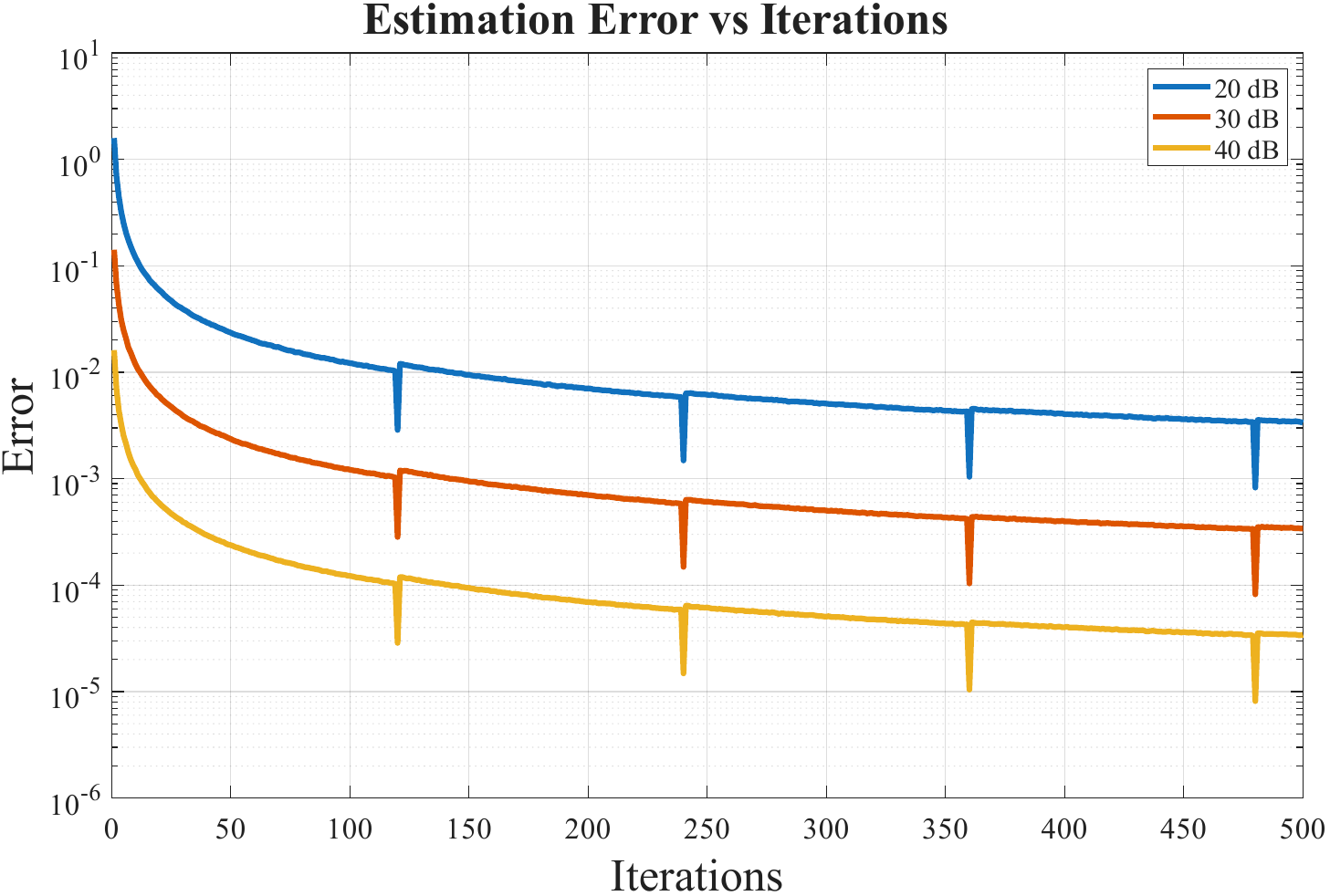}
	\vspace{-23pt}
	\caption{Estimation error with $M=10$ transmitters, $N=1000$ receivers, re-imposed every $k=120$ iterations and iid channel gains for different SNR.}
	\label{fig:sim3}
\end{figure}

Figure \ref{fig:sim3} plots the signal estimation error, defined as $\frac{\parallel \mathbf{G}-\mathbf{Z} \parallel^{2}}{\parallel \mathbf{Z} \parallel^{2}}$, for several different values of SNR. It is clear that having sufficiently large array size ensures convergence to the noise floor even for high noise levels. We also note that the rate of convergence does not depend on SNR within this range.

\section{Conclusion}\label{sconc}

We  present an algorithm that enables a large receiving array to estimate the zero-forcing matrix $\mbZ$ without CSI. Our Aggregate Processing Array implementation renders overheads independent of $N$. We prove exponential convergence in the noise free case and through simulations demonstrate significant performance improvement with increasing $N.$

\balance
\bibliographystyle{IEEEtran}
\bibliography{IEEEabrv,refs}

@inproceedings{icassp26,
  title={Scalable Beamforming for Very Large Antenna Arrays without CSI},
  author={Hamilton, Bradley and Mudumbai, Raghu and Dasgupta, Soura},
  booktitle={IEEE International Conference on Acoustics, Speech and Signal Processing (ICASSP)},
  pages={21466--21470},
  year={2026},
  organization={IEEE}
}

@book{williams1991probability,
  title     = {Probability with Martingales},
  author    = {Williams, David},
  year      = {1991},
  publisher = {Cambridge University Press}
}

@ARTICLE{wirtinger,
  author={Bouboulis, Pantelis and Theodoridis, Sergios},
  journal={IEEE Transactions on Signal Processing}, 
  title={Extension of Wirtinger's Calculus to Reproducing Kernel Hilbert Spaces and the Complex Kernel LMS}, 
  year={2011},
  volume={59},
  number={3},
  pages={964-978},
  doi={10.1109/TSP.2010.2096420}}

@ARTICLE{4Gmodular,
  author={Haberland, Bernd and Derakhshan, Fariborz and Grob-Lipski, Heidrun and Klotsche, Ralf and Rehm, Werner and Schefczik, Peter and Soellner, Michael},
  journal={Bell Labs Technical Journal}, 
  title={Radio base stations in the cloud}, 
  year={2013},
  volume={18},
  number={1},
  pages={129-152},
  doi={10.1002/bltj.21596}
  }

@INPROCEEDINGS{5Gbackhaul,
  author={Lometti, Alberto and Sestito, Vincenzo},
  booktitle={22nd International Conference on Transparent Optical Networks (ICTON)}, 
  title={Fronthaul in 5G Transport Networks: IEEE1914.1 Architecture and Requirements}, 
  year={2020},
  volume={},
  number={},
  pages={1-4},
  doi={10.1109/ICTON51198.2020.9203468}}

@ARTICLE{5Gantenna,
  author={Hussain, Rifaqat and Sharawi, Mohammad S.},
  journal={IEEE Antennas and Propagation Magazine}, 
  title={5G MIMO Antenna Designs for Base Station and User Equipment: Some recent developments and trends}, 
  year={2022},
  volume={64},
  number={3},
  pages={95-107},
  doi={10.1109/MAP.2021.3089983}}

@article{perrin2017evolving,
  title={Evolving to an Open C-RAN Architecture for 5G},
  author={Perrin, Sterling},
  journal={Fujitsu Heavy reading White Paper},
  pages={2017},
  year={2017}
}

@INPROCEEDINGS{RAN5G,
  author={Kún, Gergely and Varga, Péter János and Wührl, Tibor and Wührl, Dóra and Gyányi, Sándor and Nádai, László and Kovács, Róbert},
  booktitle={2022 IEEE 20th Jubilee World Symposium on Applied Machine Intelligence and Informatics (SAMI)}, 
  title={"Opened" or "Closed" RAN in 5G}, 
  year={2022},
  volume={},
  number={},
  pages={000347-000352},
  doi={10.1109/SAMI54271.2022.9780667}}

@article{lanzani2009remote,
  title={Remote Radio Heads and the evolution towards 4G networks},
  author={Lanzani, Christian F and Kardaras, Georgios and Boppana, Deepak},
  journal={ALTERA radiocomp white paper},
  pages={1--5},
  year={2009}
}

@article{cpri2016overview,
  title={An overview of the CPRI specification and its application to C-RAN-based LTE scenarios},
  author={De la Oliva, Antonio and Hernandez, Jose Alberto and Larrabeiti, David and Azcorra, Arturo},
  journal={IEEE Communications Magazine},
  volume={54},
  number={2},
  pages={152--159},
  year={2016},
  publisher={IEEE}
}

@ARTICLE{5g6g,
  author={Chen, Wanshi and Lin, Xingqin and Lee, Juho and Toskala, Antti and Sun, Shu and Chiasserini, Carla Fabiana and Liu, Lingjia},
  journal={IEEE Journal on Selected Areas in Communications}, 
  title={5G-Advanced Toward 6G: Past, Present, and Future}, 
  year={2023},
  volume={41},
  number={6},
  pages={1592-1619},
  doi={10.1109/JSAC.2023.3274037}}

@article{polese2023oran,
  title={Understanding O-RAN: Architecture, interfaces, algorithms, security, and research challenges},
  author={Polese, Michele and Bonati, Leonardo and D’oro, Salvatore and Basagni, Stefano and Melodia, Tommaso},
  journal={IEEE Communications Surveys \& Tutorials},
  volume={25},
  number={2},
  pages={1376--1411},
  year={2023},
  publisher={IEEE}
}

@article{ngo2024ultradense,
  title={Ultradense cell-free massive MIMO for 6G: Technical overview and open questions},
  author={Ngo, Hien Quoc and Interdonato, Giovanni and Larsson, Erik G and Caire, Giuseppe and Andrews, Jeffrey G},
  journal={Proceedings of the IEEE},
  volume={112},
  number={7},
  pages={805--831},
  year={2024},
  publisher={IEEE}
}

@inproceedings{forenza2015achieving,
  title={Achieving large multiplexing gain in distributed antenna systems via cooperation with pCell technology},
  author={Forenza, Antonio and Perlman, Stephen and Saibi, Fadi and Di Dio, Mario and Van Der Laan, Roger and Caire, Giuseppe},
  booktitle={2015 49th Asilomar Conference on Signals, Systems and Computers},
  pages={286--293},
  year={2015},
  organization={IEEE}
}

@inproceedings{rommel2018fronthaul,
  title={The fronthaul infrastructure of 5G mobile networks},
  author={Rommel, Simon and Raddo, R Thiago and Monroy, Idelfonso Tafur},
  booktitle={2018 IEEE 23rd international workshop on computer aided modeling and design of communication links and networks (CAMAD)},
  pages={1--6},
  year={2018},
  organization={IEEE}
}

@article{puglielli2015massive,
  title={Design of energy-and cost-efficient massive MIMO arrays},
  author={Puglielli, Antonio and Townley, Andrew and LaCaille, Greg and Milovanovi{\'c}, Vladimir and Lu, Pengpeng and Trotskovsky, Konstantin and Whitcombe, Amy and Narevsky, Nathan and Wright, Gregory and Courtade, Thomas and others},
  journal={Proceedings of the IEEE},
  volume={104},
  number={3},
  pages={586--606},
  year={2015},
  publisher={IEEE}
}

@article{heath2016subarray,
  title={An overview of signal processing techniques for millimeter wave MIMO systems},
  author={Heath, Robert W and Gonzalez-Prelcic, Nuria and Rangan, Sundeep and Roh, Wonil and Sayeed, Akbar M},
  journal={IEEE journal of selected topics in signal processing},
  volume={10},
  number={3},
  pages={436--453},
  year={2016},
  publisher={IEEE}
}

@article{madhow2019subarray,
  title={Design of large effective apertures for millimeter wave systems using a sparse array of subarrays},
  author={Gupta, Anant and Madhow, Upamanyu and Arbabian, Amin and Sadri, Ali},
  journal={IEEE Transactions on Signal Processing},
  volume={67},
  number={24},
  pages={6483--6497},
  year={2019},
  publisher={IEEE}
}

@article{xu2025distributed,
  title={Distributed signal processing for extremely large-scale antenna array systems: State-of-the-art and future directions},
  author={Xu, Yanqing and Larsson, Erik G and Jorswieck, Eduard A and Li, Xiao and Jin, Shi and Chang, Tsung-Hui},
  journal={IEEE Journal of Selected Topics in Signal Processing},
  year={2025},
  publisher={IEEE}
}

@inproceedings{kozick2024distributed,
  title={Distributed Antenna Arrays for Simultaneous Nulling and Sectorized Jamming},
  author={Kozick, Richard J and Dagefu, Fikadu T and Sadler, Brian M and Kong, Justin},
  booktitle={2024 IEEE Conference on Computational Imaging Using Synthetic Apertures (CISA)},
  pages={01--05},
  year={2024},
  organization={IEEE}
}

@article{liu2015fronthaul,
  title={Redesigning fronthaul for next-generation networks: beyond baseband samples and point-to-point links},
  author={Liu, Jingchu and Xu, Shugong and Zhou, Sheng and Niu, Zhisheng},
  journal={IEEE Wireless Communications},
  volume={22},
  number={5},
  pages={90--97},
  year={2015},
  publisher={IEEE}
}

@article{zhuang2025decentralized,
  title={Decentralized MIMO systems with imperfect CSI using LMMSE receivers},
  author={Zhuang, Zeyan and Zhang, Xin and Xu, Dongfang and Song, Shenghui and Eldar, Yonina C},
  journal={IEEE Journal of Selected Topics in Signal Processing},
  year={2025},
  publisher={IEEE}
}

@book{tse2005wireless,
author = {Tse, David and Viswanath, Pramod},
title = {Fundamentals of wireless communication},
year = {2005},
isbn = {0521845270},
publisher = {Cambridge University Press},
address = {USA}
}

@article{prasad2017energy,
  title={Energy efficiency in massive MIMO-based 5G networks: Opportunities and challenges},
  author={Prasad, KNR Surya Vara and Hossain, Ekram and Bhargava, Vijay K},
  journal={IEEE Wireless Communications},
  volume={24},
  number={3},
  pages={86--94},
  year={2017},
  publisher={IEEE}
}

@inproceedings{goguri2016class,
  title={A class of scalable feedback algorithms for beam and null-forming from distributed arrays},
  author={Goguri, Sairam and Peiffer, Ben and Mudumbai, Raghu and Dasgupta, Soura},
  booktitle={2016 50th Asilomar Conference on Signals, Systems and Computers},
  pages={1447--1451},
  year={2016},
  organization={IEEE}
}

@article{kumar2016distributed,
  title={Distributed MIMO multicast with protected receivers: A scalable algorithm for joint beamforming and nullforming},
  author={A. Kumar and R. Mudumbai and S. Dasgupta and U. Madhow and D. R. Brown},
  journal={IEEE Transactions on Wireless Communications},
  volume={16},
  number={1},
  pages={512--525},
  year={2016},
  publisher={IEEE}
}

@inproceedings{peiffer2017experimental,
  title={Experimental demonstration of nullforming from a fully wireless distributed array},
  author={Peiffer, Ben and Mudumbai, Raghu and Goguri, Sairam and Dasgupta, Soura and Kruger, Anton},
  booktitle={2017 IEEE International Conference on Acoustics, Speech and Signal Processing (ICASSP)},
  pages={3694--3698},
  year={2017},
  organization={IEEE}
}


{\appendices
\section{Proof Details} \label{sec:proofs}

\subsection{Proof that  \eqref{G[k]} is optimal} \label{sec:opt2}

Call $\mbe_i\in \mR^n$ the unit vector with all zeros except one in the $i$-th entry. Observe, minimizing the   Frobenius norm of a matrix is equivalent to separately minimizing the 2-norm of each column. Thus, the $i$-th column of $\mbG[k] $ in \eqref{eq:opt2} is:
\begin{equation}\label{algoobj}
	\mbG[k]\mbe_i=	\arg \min_{\mbg\in \mcR(\mbtG[k])} \mbg^H\mbg \mbox{ subject to }\mbH^{H}\mbg=\mbe_i.
\end{equation}
By definition, $\mbg\in \mcR(\mbtG[k])$ means that for some $\mbx$, $\mbg=\mbtG[k]\mbx$, i.e. \eqref{algoobj} can be replaced by  $\mbG[k]\mbe_i=\mbtG[k]\mbx^*$ with
\[ 
\mbx^*=	\arg \min_{\mbx\in \mC^n} \mbx^H\mbtG^H[k]\mbtG[k]\mbx \mbox{ subject to }\mbH^{H}\mbtG[k]\mbx=\mbe_i.
 \]
 
 To solve for \(\mbx^*\), we construct the Lagrangian with the complex multiplier vector \(\mblambda\) using the Wirtinger calculus \cite{wirtinger}:
\begin{align}
\mathcal{L}(\mbx, \mblambda) &= \mbx^H \mbtG^H[k] \mbtG[k] \mbx \nonumber \\
	& - \mblambda^H (\mbH^H \mbtG[k] \mbx - \mbe_i) - (\mbH^H \mbtG[k] \mbx - \mbe_i)^H \mblambda 
\end{align}

Taking the formal partial derivative with respect to \(\mbx^H\) and setting it to the zero vector yields the stationary point condition:
\begin{align}
\nabla_{\mbx} \mathcal{L} &= \mbtG^H[k] \mbtG[k] \mbx - (\mbH^H \mbtG[k])^H \mblambda = \mathbf{0} \nonumber \\
\implies \mbx &= (\mbtG^H[k] \mbtG[k])^{-1} \mbtG^H[k] \mbH \mblambda \label{eq:x_lambda}
\end{align}

We determine \(\mblambda\) by substituting (\ref{eq:x_lambda}) into the linear equality constraint \(\mbH^{H}\mbtG[k]\mbx=\mbe_i\):
\begin{align}
\mbH^H \mbtG[k] & \left( (\mbtG^H[k] \mbtG[k])^{-1} \mbtG^H[k] \mbH \right) \mblambda = \mbe_i \nonumber \\
\implies \mblambda &= \left( \mbH^H \mbtG[k] (\mbtG^H[k] \mbtG[k])^{-1} \mbtG^H[k] \mbH \right)^{-1} \mbe_i \label{eq:lambda_sol}
\end{align}

Substituting \(\mblambda\) from (\ref{eq:lambda_sol}) back into (\ref{eq:x_lambda}), we obtain the optimal vector \(\mbx^*\):
\begin{align}
\mbx^* = & \left(\mbtG^H[k] \mbtG[k] \right)^{-1} \mbtG^H[k] \mbH  \nonumber \\
	& \times \left( \mbH^H \mbtG[k] (\mbtG^H[k] \mbtG[k])^{-1} \mbtG^H[k] \mbH \right)^{-1} \mbe_i
\end{align}
Thus we have:
\begin{align}
		\mbG[k]\mbe_i&=	\mbtG[k](\mbtG[k]^{H}\mbtG[k])^{-1}\mbtG[k]^{H}\mbH \nonumber \\
		\times &\left (\mbH^{H}\mbtG[k](\mbtG[k]^{H}\mbtG[k])^{-1}\mbtG[k]^{H}\mbH\right )^{-1}\mbe_i. \label{eq:gkei}
\end{align}
Since \eqref{eq:gkei} holds for all $\mbe_i,~i \in 1 \dots M$, \eqref{G[k]} follows.

\subsection{Proof of Lemma \ref{lemma:iterative_update_equivalence}} \label{sec:iterative_update_equivalence}

The matrix \(\mbtG[k] \doteq [\mbG[k-1]~\mbw[k]]\) defines the range space for the optimization search. Since the whitened trial vector \(\mbw^\perp[k] = \mbw[k] - \mbG[k-1]\mby[k]\) is a linear combination of the columns of \(\mbtG[k]\), the block matrix \(\mbU[k] = [\mbG[k-1]~\mbw^\perp[k]]\) spans the exact same range space as \(\mbtG[k]\). 

Since the whitened trial vector \(\mbw^\perp[k] = \mbw[k] - \mbG[k-1]\mby[k]\) is a linear combination of the columns of \(\mbtG[k]\), the block matrix \(\mbU[k] = [\mbG[k-1]~\mbw^\perp[k]]\) spans the exact same range space as \(\mbtG[k]\). We can demonstrate this equivalence explicitly by factoring the block matrix:

\begin{align}
\mbU[k] &= \mbtG[k] \begin{bmatrix} \mathbb{I}_M & -\mby[k] \\ \mathbf{0}^T & 1 \end{bmatrix}
\end{align}


Because the column space remains unchanged \(\mcR(\mbU[k]) \equiv \mcR(\mbtG[k])\), we can rewrite the optimization problem originally posed in \eqref{eq:opt2} directly in terms of the range space of the orthogonalized block matrix \(\mbU[k]\):
\begin{align}
    \mbG[k] &= \argmin_{ \mcR( \mbG ) \subset \mcR(\mbU[k]) } \norm{\mbG}_F,~ \mbox{subject to } \mbG^H \mbH = \mathbb{I}_M \label{eq:opt3}
\end{align}

Applying the derivation in lemma \ref{lemma:opt2} to \eqref{eq:opt3} yields a solution directly in terms of \(\mbU[k]\):
\begin{align}
    \mbG[k] &= \mbU[k](\mbU[k]^{H}\mbU[k])^{-1}\mbU[k]^{H}\mbH \nonumber \\
    	& \left (\mbH^{H}\mbU[k](\mbU[k]^{H}\mbU[k])^{-1}\mbU[k]^{H}\mbH\right )^{-1} \label{eq:g_u_sub}
\end{align}

By construction, the whitened trial vector is orthogonal to the columns of the channel matrix, i.e. \((\mbw^\perp[k])^H\mbH = \mathbf{0}\). Using the inductive premise that the previous weight matrix satisfies the zero-forcing constraint \(\mbG^H[k-1]\mbH = \mathbb{I}_M\), we evaluate the inner product:
\begin{align}
    \mbU^H[k] \mbH &= \begin{bmatrix} \mbG^H[k-1]\mbH \\ (\mbw^\perp[k])^H\mbH \end{bmatrix} = \begin{bmatrix} \mathbb{I}_M \\ \mathbf{0} \end{bmatrix} \label{eq:uproj}
\end{align}
Consequently, its conjugate transpose is \(\mbH^H \mbU[k] = [\mathbb{I}_M~\mathbf{0}]\).

Let the inverse of the Gram matrix be partitioned into block components:
\begin{align}
    \mbM &= (\mbU^H[k] \mbU[k])^{-1} = \begin{bmatrix} \mbM_{11} & \mbM_{12} \\ \mbM_{21} & \mbM_{22} \end{bmatrix}
\end{align}
Substituting the expression \eqref{eq:uproj} into the rightmost inverse term of \eqref{eq:g_u_sub} yields:
\begin{align}
    \left( \mbH^H \mbU[k] \mbM \mbU^H[k] \mbH \right)^{-1} &= \left( [\mathbb{I}_M~\mathbf{0}] \begin{bmatrix} \mbM_{11} & \mbM_{12} \\ \mbM_{21} & \mbM_{22} \end{bmatrix} \begin{bmatrix} \mathbb{I}_M \\ \mathbf{0} \end{bmatrix} \right)^{-1} \nonumber \\
    & = \mbM_{11}^{-1} \label{eq:gram1}
\end{align}
Similarly, the leftmost term of \eqref{eq:g_u_sub} gives:
\begin{align}
    \mbU[k] \mbM \mbU^H[k] \mbH &= \mbU[k] \begin{bmatrix} \mbM_{11} & \mbM_{12} \\ \mbM_{21} & \mbM_{22} \end{bmatrix} \begin{bmatrix} \mathbb{I}_M \\ \mathbf{0} \end{bmatrix} \nonumber \\
    &= \mbU[k] \begin{bmatrix} \mbM_{11} \\ \mbM_{21} \end{bmatrix} \label{eq:gram2}
\end{align}
Combining \eqref{eq:gram1} and \eqref{eq:gram2}, we can now simplify \eqref{eq:g_u_sub}  as:
\begin{align}
    \mbG[k] &= \mbU[k] \begin{bmatrix} \mbM_{11} \\ \mbM_{21} \end{bmatrix} \mbM_{11}^{-1} = \mbU[k] \begin{bmatrix} \mathbb{I}_M \\ \mbM_{21} \mbM_{11}^{-1} \end{bmatrix}
\end{align}
Expanding the block matrix \(\mbU[k] = [\mbG[k-1]~\mbw^\perp[k]]\) isolates the update term:
\begin{align}
    \mbG[k] &= \mbG[k-1] + \mbw^\perp[k] \mbM_{21} \mbM_{11}^{-1} \label{eq:g_block_expanded}
\end{align}

To solve for \(\mbM_{21} \mbM_{11}^{-1}\), we construct the Gram matrix:
\begin{align}
    \mbU^H[k] \mbU[k] &= \begin{bmatrix} \mbG^H[k-1]\mbG[k-1] & \mbG^H[k-1]\mbw^\perp[k] \\ (\mbw^\perp[k])^H\mbG[k-1] & (\mbw^\perp[k])^H\mbw^\perp[k] \end{bmatrix} \nonumber
\end{align}
We can rewrite this in terms of the cross-correlation vector \(\mrho[k] \doteq (\mbw^\perp[k])^H \mbG[k-1]\) as:
\begin{align}
    \mbU^H[k] \mbU[k] &= \begin{bmatrix} C_\mbG & \mrho^H[k] \\ \mrho[k] & \norm{\mbw^\perp[k]}^2 \end{bmatrix}
\end{align}
Using the standard block matrix inversion identity for the lower-left block \(\mbM_{21}\), we find:
\begin{align}
    \mbM_{21} &= -\frac{1}{\norm{\mbw^\perp[k]}^2} \mrho[k] \mbM_{11}
\end{align}
Right-multiplying both sides by \(\mbM_{11}^{-1}\) provides the necessary scalar-vector term:
\begin{align}
    \mbM_{21} \mbM_{11}^{-1} &= -\frac{\mrho[k]}{\norm{\mbw^\perp[k]}^2} \label{eq:m_sub}
\end{align}

Substituting \eqref{eq:m_sub} into \eqref{eq:g_block_expanded} yields:
\begin{align}
    \mbG[k] &= \mbG[k-1] - \mbw^\perp[k] \frac{\mrho[k]}{\norm{\mbw^\perp[k]}^2}
\end{align}
Since \(\mrho[k] = (\mbw^\perp[k])^H \mbG[k-1]\), we expand it to reveal the full matrix structure:
\begin{align}
    \mbG[k] &= \mbG[k-1] - \frac{\mbw^\perp[k] (\mbw^\perp[k])^H \mbG[k-1]}{\norm{\mbw^\perp[k]}^2}
\end{align}
Factoring \(\mbG[k-1]\) out to the right yields the desired \eqref{eq:iciter}.

\subsection{Proof of Lemma \ref{lerror}} \label{serr}
Observe 
\[ 
\mbtG^H[k]\mbtG[k]=\begin{bmatrix}
\mbG[k-1]\mbG^H[k-1]& \mbG^H[k-1]\mbw[k]\\
\mbw^H[k-1]\mbG[k] &\mbw^H[k-1]\mbw[k].
\end{bmatrix}
 \]
 Thus, $s[k]$ is one of its Schur complements. Then \eqref{delta} follows from \eqref{beta} and the fact that $\mbtG[k]$ is bounded.
 
 Then,
 \begin{align}
 & \left( \mbtG[k]\mbtG^H[k]\right )^{-1}	\notag\\
 &=
 	\begin{bmatrix}
 		\left(\mbG[k-1]^H\mbG[k-1]\right)^{-1} & 0 \\
 		0^T & 0
 	\end{bmatrix}\notag\\
 	&+\frac{1}{s[k]}
 	\begin{bmatrix}
 		\left(\mbG[k-1]^H\mbG[k-1]\right)^{-1}
 		\mbG[k]^H\mbw[k] \\
 		-1
 	\end{bmatrix}\notag\\
 	&\times  \begin{bmatrix}
 		\mbw[k]^H\mbG[k-1]
 		\left(\mbG[k-1]^H\mbG[k-1]\right)^{-1} & -1
 	\end{bmatrix}\notag\\
 	&=\begin{bmatrix}
 	\left(\mbG[k-1]^H\mbG[k-1]\right)^{-1} & 0 \\
 	0^T & 0
 	\end{bmatrix} \notag \\
 	&+\frac{1}{s[k]}\begin{bmatrix}
 	\mbS[k]\mbw[k] \\
 		-1
 	\end{bmatrix}\begin{bmatrix}
 	\mbw[k]^H\mbS[k] & -1
 	\end{bmatrix}.\label{invWW}
 \end{align}
 Because of \eqref{G[k]}
 \begin{equation}
 	\mbG[k]^{H}\mbG[k]=\left (\mbH^{H}\mbtG[k](\mbtG[k]^{H}\mbtG[k])^{-1}\mbtG[k]^{H}\mbH\right )^{-1}\label{GG}
 \end{equation}
 Thus from \eqref{GTH}
 \begin{align*}
 	(\mbG^H[k]\mbG[k])^{-1}&=\mbH^{H}\mbtG[k](\mbtG[k]^{H}\mbtG[k])^{-1}\mbtG[k]^{H}\mbH\\
 	&=\begin{bmatrix}
 		I & \mbH[k]^H\mbw[k]
 	\end{bmatrix}(\mbtG[k]^{H}\mbtG[k])^{-1}\begin{bmatrix}
 		I \\ \mbw^H[k]\mbH[k]\\
 	\end{bmatrix}.
 \end{align*}
 Consequently, from \eqref{invWW}
 	\begin{align*}
 	(\mbG^H[k]\mbG[k])^{-1}&=(\mbG^H[k-1]\mbG[k-1])^{-1}\\&+\dfrac{1}{s[k]}(\mbS[k]-\mbH)\mbw[k]\mbw^H[k](\mbS^H[k]-\mbH^H)\\
 	&=(\mbG^H[k-1]\mbG[k-1])^{-1}\\
 	&+\dfrac{\mbD[k]\mbw[k]\mbw^H[k]\mbD^H[k]}{s[k]}
 \end{align*}

}



 




\end{document}